\documentclass[pra,aps,reprint,superbib,superscriptaddress,twocolumn]{revtex4-2}
\usepackage{amsmath,bm,bbm}
\usepackage{amstext}
\usepackage{epsfig}
\usepackage{xcolor}
\usepackage{subfig}
\usepackage{graphicx}
\usepackage{multirow}
\usepackage{array}
\usepackage{tikz,pgfplots}
\usepackage{MnSymbol}
\usepackage{dsfont}
\usepackage{bbold}
\usepackage{physics}
\usepackage{mathtools}
\usepackage{hyperref}
\usepackage{bm}
\usepackage{xspace}
\usepackage{algorithm2e}
\usepackage{ulem}
\hypersetup{
    colorlinks=true,
    citecolor=gray,
    filecolor=blue,
    linkcolor=blue,
    urlcolor=red
}

\usepackage{mathrsfs}

\definecolor{dgreen}{rgb}{0,.5,0}
\definecolor{dred}{rgb}{.7,.0,.0}

\newcommand{\bmtheta}{{\bm\theta}}

\newcommand{\be}{\begin{eqnarray}}
\newcommand{\ee}{\end{eqnarray}}

\usepackage{xr}
\usepackage{float}

\DeclarePairedDelimiter\ceil{\lceil}{\rceil}

\begin{document}

\title{First Quantization Encoding Algorithms for Molecular Systems with Operator-Level Fermionic Constraints}

\author{Hamzat A. Akande}
\affiliation{ICGM, Univ Montpellier, CNRS, ENSCM, Montpellier, France}

\author{Benjamin Lasorne}
\affiliation{ICGM, Univ Montpellier, CNRS, ENSCM, Montpellier, France}

\author{Bruno Senjean}
\email{bruno.senjean@umontpellier.fr}
\affiliation{ICGM, Univ Montpellier, CNRS, ENSCM, Montpellier, France}

\begin{abstract}

The encoding of electronic structure problems on quantum computers can generally be classified into two representations: first and second quantization. 
In second quantization, a system of $N$ electrons distributed among $M$ spin-orbitals is naturally mapped onto $M$ qubits, for instance through the Jordan–Wigner transformation, where each qubit encodes the 
zero or one electron
occupation of a spin-orbital. In contrast, first quantization, together with a binary numeral system (also known as log-encoding) for the natural integers labeling the $M$ spin-orbital indices,
requires only $N\ceil{\log_2(M)}$ qubits, offering an asymptotically more efficient representation in the regime $N \ll M$.
Although several fault-tolerant quantum algorithms have demonstrated favorable scaling within the first-quantized framework, enforcing the antisymmetry of the fermionic wavefunction remains a major challenge. Unlike in second quantization, where fermionic antisymmetry is naturally incorporated into the representation, first quantization requires additional antisymmetrization circuits with ancilla qubits to enforce fermionic statistics. 
This overhead can hinder its practical implementation on noisy intermediate-scale quantum (NISQ) devices.
In this work, we address the first-quantized electronic structure problem by enforcing fermionic antisymmetry through operator-level penalty terms, thereby eliminating the need for explicit antisymmetrization circuits. As a proof of concept, we demonstrate the successful preparation of antisymmetric ground states for the H$_2$, H$_3$, and H$_4$ molecular chains using the variational quantum eigensolver with a hardware-efficient ansatz that does not explicitly preserve antisymmetry.
\end{abstract}

\maketitle

Quantum computing has been progressively solving the electronic structure problem, whereas classical computing faces limitations as the system increases in size~\cite{RevModPhys.92.015003, ayral2023quantum, Aspuru2005, Bauer2020}. 
However, several fully quantum algorithms are yet to be implemented on the current quantum hardware due to their architectural complexities~\cite{intermediate-scalequantum2022, chuang1995quantum, unruh1995maintaining, an2023linear,nguyen2022block, wan2021block, low2019hamiltonian}, 
while hybrid quantum algorithms are practicable for computing the ground state energy of small molecules~\cite{peruzzo2014variational,mcclean2016theory,hempel2018quantum, fedorov2022vqe,tilly2022variational}. The choice of an algorithm for simulating a quantum system depends on a number of factors such as the capabilities and limitations of the available quantum hardware,
the nature of the molecule under consideration, and the molecular properties we are interested in. 

In general, there are two core quantum algorithms for estimating the ground-state energy of a molecule associated with local qubit operators, namely quantum phase estimation (QPE) and variational quantum eigensolver (VQE) algorithms \cite{Aspuru2005,peruzzo2014variational}. QPE is a fully quantum algorithm that could be optimally scalable for future fault-tolerant quantum computers (FTQC) equipped with deep circuits and extensive ancilla registers. Their current operations render them impractical for near-term noisy intermediate-scale quantum (NISQ) devices.
VQE is a hybrid quantum-classical algorithm whose efficiency is mainly based on the category of ansatz used. 
The ansätze are broadly divided into two categories: physically motivated ansatz~\cite{peruzzo2014variational} and hardware-efficient ansatz (HEA)~\cite{kandala2017hardware}. 
Records exist of the implementation of HEA on a real quantum computer 
to solve the second-quantized electronic structure problem using limited quantum resources, whereas the chemically inspired ansatz struggles to be feasible with large quantum resources~\cite{peruzzo2014variational,mcclean2016theory,hempel2018quantum,fedorov2022vqe,tilly2022variational,nys2023quantum, adriano2026quantum}.
In second quantization, the number of qubit requirements scales linearly with the number of spin-orbitals, $M$. For the full configuration interaction (FCI) approach targeting the complete basis set (CBS) limit, the number of electrons \(N\) remains fixed, while the number of spin-orbitals \(M\) may in principle increase with no upper bound.
 In the $N \ll M$ limit, such a linear scaling may face a major resource limitation.
 However, first quantization provides an explicit representation of the state of the \(N\) electrons in separate qubit registers. 
 Each qubit register encodes \(M\) different single-particle states (spin-orbitals) and hence requires \(\lceil\log_2 M\rceil\) qubits. Thus, the scaling becomes \(\mathcal{O}(N\log_2 M)\) qubits instead of $\mathcal{O}(M)$~\cite{RevModPhys.92.015003,ayral2023quantum,toloui2013quantum,babbush2018exponentially,ku2026benchmarking}.

First-quantized wave functions can be represented through two complementary approaches (standard in the context of molecular quantum dynamics), namely, the finite basis representation (FBR), which is a method based on projections of expansion coefficients of the wave function in terms of a truncated basis (or restricted CI space)~\cite{d2023challenges}, and the Discrete Variable Representation (DVR), which is a localization method sampling system properties at discrete positions ~\cite{horiba2024construction,georges2025quantum}. 
In either method, the many-electron wavefunction is constructed in the full tensor-product Hilbert space of Hartree product states, denoted $\mathcal{H}_{1}^{\otimes N}$, 
if $\mathcal{H}_{1}$ denotes the one-particle Hilbert space of size $M$, and if the $N$ particles are identical.
Hence, implementing fermionic antisymmetry is explicitly required
for $N$ fermions upon restricting $\mathcal{H}_{1}^{\otimes N}$ to the antisymmetric tensor-product subspace of Slater determinants, denoted $\bigwedge^N\mathcal{H}_1$~\cite{Abrams1997, Abrams1999, Aspuru2005,babbush2018exponentially,Berry2018,toloui2013quantum,liu2026low}. 
In the literature, antisymmetrizers are designed as preprocessing circuits based on quantum sorting networks or related shuffle algorithms applied to a Hartree product state (or an ordered list of occupied orbitals) to produce a Slater determinant ~\cite{Abrams1997, Berry2018, babbush2018exponentially, low2019hamiltonian, rule2026recursive, stetcu2025antisymmetrization}. 
The quantum circuit incurs a substantial cost since classical sorting networks have been shown to achieve $O(N \log N \log M)$  in gate complexity, with the necessity for the ancillary overhead of $\mathcal{O}(N\log^2N\log M)$ \cite{Berry2018}. In recent advancement to achieve lower ancillary costs, the recursion scheme was introduced to have a lower ancilla overhead of $\mathcal{O}(\sqrt{M})$ but incurs a higher complexity in the T-gate complexity of $\mathcal{O}(N^2\sqrt{M})$ \cite{rule2026recursive}. In addition to these approaches, there is a more generalized method for symmetry-projecting onto irreducible representations of finite groups that includes the permutation group \cite{bastidas2025unification, lacroix2023symmetry}. Another alternative way would be to design the quantum variational circuit itself to satisfy the anti-symmetry property inherently during circuit execution. This property is not always satisfied when using the standard hardware-efficient ansatz (HEA)\cite{horiba2024construction}. A further possibility includes projecting explicitly to the desired antisymmetric representation either before or after executing the variational quantum circuit \cite{d2023challenges}. Thus, most existing first-quantization approaches have been tied to implementing antisymmetric circuits for state preparation~\cite{georges2025quantum,su2021fault}.
On the other hand, in the second-quantized setting, the anti-symmetry is automatically fulfilled by the creation and annihilation operators, which satisfy the anticommutation relations~\cite{Jordan1928, BRAVYI2002210}. In contrast, particle number and spin symmetries have usually been enforced using soft penalty terms in the objective function~\cite{Ryabinkin2019, Kuroiwa2021, carobene2023sequence} or by using a symmetry-adapted circuit~\cite{gard2020efficient, jones2025dynamic}. Additionally, some works have considered constructing symmetry-adapted references or pruning the ansatz so that it stays inside a chosen irreducible representation\cite{mondal2025determination, he2026hamiltonian}. 
 
In the interest of practical simulation of the log-encoded (binary numeral system for the natural integers labeling the spin-orbital indices) first-quantized formalism, we propose to impose fermionic constraints directly within the Hilbert space through a penalization method that separates antisymmetric states from the others, thus bypassing the construction of a complex antisymmetry circuit. 
The addition of soft penalty terms will increase the energies of the bosonic and mixed-symmetry subspaces while leaving the energy of the totally antisymmetric sector invariant, such that any quantum algorithm can be used to extract the antisymmetric ground state.
As a proof of concept, we perform VQE and iterative VQE (IVQE)~\cite{akande2025variational} simulations to prepare the 
ground states of $\text{H}_2$, $\text{H}_3$, and $\text{H}_4$ molecular chains
using the HEA that does not preserve antisymmetry, and show that we indeed recover antisymmetric states.

\section{Conceptual background}
\label{sec:Conc-back}

\subsection{First quantization}

\subsubsection{Tensor-product Hilbert space and fermionic subspace}

Let $\{\chi_p\}_{p=1}^{M}$ be an orthonormal basis of $M \geq 1$
electronic spin-orbitals supposed to be known from the outset.
We shall call it the one-body basis.
The corresponding one-electron Hilbert space is
\begin{equation}
\mathcal{H}_1
=
\operatorname{span}\{\chi_p\}_{p=1}^{M}
\cong
\mathbb{C}^{M},
\end{equation}
where the $\cong$ symbol denotes the canonical isomorphism between a
one-electron state vector in $\mathcal{H}_1$ and its $M$ complex
components with respect to the predefined one-body basis of dimension
$M$.

For $N>1$ identical particles, the corresponding $N$-particle
tensor-product space is
\begin{equation}
\mathcal{H}_N
=
\mathcal{H}_1^{\otimes N}
\cong
\left(\mathbb{C}^{M}\right)^{\otimes N}.
\end{equation}
A natural product basis of this space is provided by the
so-called Hartree products,
\begin{equation}
\chi_{p_1}(1)\chi_{p_2}(2)\cdots\chi_{p_N}(N),
\qquad
p_i=0,\ldots,M-1,
\end{equation}
and its dimension is thus
\begin{equation}
	\dim\mathcal{H}_N
	=
	M^N.
	\label{eq:MN}
\end{equation}
Eq.~\eqref{eq:MN} gives the possibility of extending the first quantization encoding to the Hilbert space spanned by $N$ qudits of dimension $M$ through direct natural number encoding instead of binary encoding,
as later discussed in Sec.~\ref{sec:qubit_encoding_1st_2nd}. 
However, in this work, we focus on log-encoding qubit-based algorithms.

Since electrons are fermions, the physical $N$-electron Hilbert
space is the antisymmetric subspace,
$\mathcal{H}_N^{\mathrm{F}}\subset\mathcal{H}_N$, defined as
\begin{equation}
\mathcal{H}_N^{\mathrm{F}}
=
\bigwedge^N\mathcal{H}_1
\cong
\bigwedge^N\mathbb{C}^{M}.
\end{equation}
A natural basis of this space is provided by the
Slater determinants,
\begin{equation}
|\Phi_{p_1\cdots p_N}\rangle = \frac{1}{\sqrt{N!}}
\det\!\left[\chi_{p_i}(j)\right]_{i,j=1}^{N},
 \label{eq:slaterdet}
\end{equation}
constructed from $N$ distinct spin-orbitals among the $M\geq N$
available spin-orbitals. Their number, and hence the dimension of the
fermionic subspace, is
\begin{equation}
\dim\mathcal{H}_N^{\mathrm{F}}
=
\binom{M}{N}
<
M^N
=
\dim\mathcal{H}_N.
\end{equation}

\subsubsection{Permutation invariance: symmetry sectors and partitions}
\label{sec:perm_sectors}
The symmetric group $S_N$ acts naturally on $\mathcal{H}_N$ via permutations of the particle labels in the Hartree products and their linear combinations. In the qubit representation, $\mathcal{H}_N = \mathcal{H}_1^{\otimes N}$, where 
$\mathcal{H}_1 = \mathbb{C}^{M}$ is the Hilbert space of a single electron register of dimension $M = 2^m$, and $m$ denotes the number of qubits per register. For identical particles, the first-quantized Hamiltonian is invariant under this action,
\begin{equation}
	[\hat{H},\hat{P}_{\pi}]=0,
	\qquad
	\forall\,\pi\in S_N,
\end{equation}
where $\hat{P}_{\pi}$ is the unitary operator representing the
particle-label permutation $\pi\in S_N$ on $\mathcal{H}_N$.
According to Schur--Weyl duality~\cite{Schur1901,weyl1946classical,FultonHarris1991,GoodmanWallach2009},
$\mathcal{H}_N$ can be decomposed into different symmetry sectors
associated with the irreducible representations (irreps) of $S_N$~\cite{JamesKerber1981,Sagan2001}, which are labeled by the integer partitions of $N$,
$\lambda=(\lambda_1,\ldots,\lambda_{\ell(\lambda)})\vdash N$,
with $\sum_{i=1}^{\ell(\lambda)}\lambda_i=N$,
\begin{equation}
	\mathcal{H}_N
	=
	\bigoplus_{\substack{\lambda\vdash N\\ \ell(\lambda)\leq M}}
	\mathcal{H}^{[\lambda]},
\end{equation}
where $\mathcal{H}^{[\lambda]}$ denotes the full isotypic sector
associated with the partition $\lambda$, including its multiplicity,
and $\ell(\lambda)$ denotes the length of $\lambda$, \textit{i.e.},
the number of rows in the corresponding Young
diagram~\cite{Coleman1968,Shavitt1984,Pauncz1995,Hamermesh1962}.
The bosonic and fermionic sectors, respectively, correspond to the partitions
\begin{equation}
	\lambda=(N)
	\qquad\text{and}\qquad
	\lambda=(1^N)=(1, \cdots, 1),
\end{equation}
with $\ell((N))=1$ and $\ell((1^N))=N$.
Specifically, the physical $N$-electron Hilbert space is the totally
antisymmetric sector,
\begin{equation}
	\mathcal{H}_N^{\mathrm{F}}
	=
	\bigwedge^N\mathcal{H}_1
	=
	\mathcal{H}^{[1^N]},
\end{equation}
while the requirement $\ell((1^N))=N\leq M$ directly encodes the Pauli exclusion principle, as the totally antisymmetric sector vanish for $N>M$.
The physical space for $N>1$ identical bosons, on the other hand, would be the totally symmetric sector,
$\mathcal{H}_N^{\mathrm{B}}\equiv\operatorname{Sym}^N\mathcal{H}_1=\mathcal{H}^{[N]}$, spanned by permanents with multiple occupation allowed, of dimension $\binom{M+N-1}{N}<M^N$; it is unphysical for electrons. The rest of the sector, $\lambda\neq\lbrace (N),(1^N) \rbrace$, have mixed permutation symmetry and are assembled into
\begin{equation}
	\mathcal{H}_N^{\mathrm{mixed}}
	=
	\bigoplus_{\substack{\lambda\vdash N\\
			\lambda\neq(N),(1^N)\\
			\ell(\lambda)\leq M}}
	\mathcal{H}^{[\lambda]},
\end{equation}
such that
\begin{equation}
	\mathcal{H}_N
	=
	\mathcal{H}_N^{\mathrm{F}}
	\oplus
	\mathcal{H}_N^{\mathrm{B}}
	\oplus
	\mathcal{H}_N^{\mathrm{mixed}},
\end{equation}
and the dimension of the remaining mixed-symmetry subspace is obtained as
\begin{equation}
	\dim\mathcal{H}_N^{\mathrm{mixed}}
	=
	M^N
	-
	\binom{M+N-1}{N}
	-
	\binom{M}{N}.
\end{equation}

\subsubsection{Relative size of the fermionic sector}
Since the unconstrained $N$-particle tensor-product space can be split into
fermionic, bosonic, and mixed symmetry subspaces, we can compute the relative
size of the fermionic subspace, for a particular number of particles $N$, by
\begin{equation}
    f_N^{\mathrm{F}}(M) = \frac{\dim\mathcal{H}_N^{\mathrm{F}}}
    {\dim\mathcal{H}_N}=\frac{\binom{M}{N}}{M^N}.
\end{equation}
Equivalently,
\begin{equation}
f_N^{\mathrm{F}}(M)=\frac{1}{N!}\prod_{k=0}^{N-1}\left(1-\frac{k}{M}\right).
\end{equation}
Thus, at fixed $N$ and in the CBS limit,
\begin{equation}\label{eq:1stQ_asymptotic}
    f_N^{\mathrm{F}}(M \rightarrow\infty)\longrightarrow \frac{1}{N!}.
\end{equation}
In such a regime, only a tiny fraction $1/N!$ of the full tensor-product
space corresponds to the physical fermionic subspace. Such a fraction drops
factorially with the increasing number of electrons; for instance,
\begin{equation}
f_N^{\mathrm{F}}(M)
\longrightarrow
\frac{1}{2},
\quad
\frac{1}{6},
\quad
\frac{1}{10!}
\simeq
2.76\times10^{-7}
\end{equation}
for $N=2$, $3$, and $10$, respectively, as $M\to\infty$.
Such sparseness provides us with the main benefit of the first-quantized
representation against the second-quantized formalism.

\subsection{Second quantization}

\subsubsection{Fock space and particle-number sectors}

We now move from the first-quantized description with a fixed number
of electrons, $N$, to the second-quantized formalism, while retaining
a fixed number of spin-orbitals, $M$.
From the previously introduced one-electron Hilbert space
$\mathcal{H}_1$ of dimension $M$, the fermionic Fock space is defined
as the direct sum of all antisymmetric $N$-electron Hilbert spaces
(particle-number sectors), where $N$ can take any integer value from
$0$ to $M$, \textit{i.e.}, any allowed total occupation number,
\begin{equation}
\mathcal{F}_M^{\mathrm{F}}
=
\mathcal{F}^{\mathrm{F}}(\mathcal{H}_1)
=
\bigoplus_{N=0}^{M}
\bigwedge^N\mathcal{H}_1
=
\bigoplus_{N=0}^{M}
\mathcal{H}_N^{\mathrm{F}}.
\end{equation}
Note that $M$ is implicitly specified by the very definition of
$\mathcal{H}_1$, since $M=\dim\mathcal{H}_1$.

Within this direct sum,
\begin{equation}
\mathcal{H}_0^{\mathrm{F}}
=
\bigwedge^0\mathcal{H}_1
\cong
\mathbb{C}
\end{equation}
is the one-dimensional vacuum sector spanned by the vacuum state
$\ket{\varnothing}$. Once a normalized vacuum state and a phase
convention are chosen, the successive action of the creation operators
determines the occupation-number basis states, including
their relative fermionic signs; the arbitrary global phase of the
vacuum has no physical consequence.
Within a quantum-computing context, we can thus choose this global
phase to be zero. In the standard occupation-number encoding, the
vacuum state is then naturally represented by the all-zero
computational basis state of the $M$-qubit register,
\begin{equation}
\ket{\varnothing}
=
\ket{0}^{\otimes M}
=
\ket{00\cdots 0}.
\end{equation}

Thus, the fixed-$N$ Hilbert spaces
$\mathcal{H}_N^{\mathrm{F}}$ introduced above become the $N$-electron
sectors of the full fermionic Fock space, the dimension of which is
\begin{equation}
\dim\mathcal{F}_M^{\mathrm{F}}
=
\sum_{N=0}^{M}
\binom{M}{N}
=
2^M.
\end{equation}
The latter provides the natural framework for
introducing creation and annihilation operators. For each spin-orbital
$\chi_p$, the fermionic creation and annihilation operators,
$\hat{a}_p^\dagger$ and $\hat{a}_p$, respectively, act between
adjacent particle-number sectors according to
\begin{equation}
\hat{a}_p^\dagger:
\mathcal{H}_N^{\mathrm{F}}
\longrightarrow
\mathcal{H}_{N+1}^{\mathrm{F}},
\qquad
\hat{a}_p:
\mathcal{H}_N^{\mathrm{F}}
\longrightarrow
\mathcal{H}_{N-1}^{\mathrm{F}}.
\end{equation}
They satisfy the canonical fermionic anticommutation relations,
\begin{equation}
\left\{
\hat{a}_p,\hat{a}_q^\dagger
\right\}
=
\delta_{pq}\hat{1},
\end{equation}
and
\begin{equation}
\left\{
\hat{a}_p,\hat{a}_q
\right\}
=
\left\{
\hat{a}_p^\dagger,\hat{a}_q^\dagger
\right\}
=
0.
\end{equation}
In particular,
$\left(\hat{a}_p^\dagger\right)^2
=
\hat{a}_p^2
=
0$,
which expresses the Pauli exclusion principle at the operator level.

The occupation-number operator associated with the spin-orbital
$\chi_p$ is defined as
$\hat{n}_p
=
\hat{a}_p^\dagger\hat{a}_p$.
For fermions, its eigenvalues are restricted to
$n_p\in\{0,1\}$,
corresponding to an unoccupied or occupied spin-orbital, respectively.
The total particle-number operator is then defined as
\begin{equation}
\hat{N}
=
\sum_{p=0}^{M-1}\hat{n}_p
=
\sum_{p=0}^{M-1}\hat{a}_p^\dagger\hat{a}_p.
\end{equation}
The particle-number sectors of the fermionic Fock space are the
eigenspaces of $\hat{N}$,
\begin{equation}
\mathcal{H}_N^{\mathrm{F}}
=
\left\{
\ket{\Psi}\in\mathcal{F}_M^{\mathrm{F}}
\; \middle| \;
\hat{N}\ket{\Psi}
=
N\ket{\Psi}
\right\},
\end{equation}
with $N=0,\ldots,M$.
For a closed electronic system (typically an isolated molecule), the electronic Hamiltonian $\hat{H}$ conserves the number of electrons and satisfies $[\hat{H},\hat{N}]
=
0$.
Thus, each particle-number sector $\mathcal{H}_N^{\mathrm{F}}$ is
invariant under $\hat{H}$, with $\hat{N}$ as the corresponding
conserved observable.

\subsubsection{Relative size of the fixed-particle-number sector}
A consideration parallel to the relative sector-size analysis presented above in the  first-quantized picture can be made in the second-quantized picture upon introducing
\begin{equation}
    g_N^{\mathrm{F}}(M)
    =
    \frac{\dim\mathcal{H}_N^{\mathrm{F}}}
    {\dim\mathcal{F}_M^{\mathrm{F}}}
    =\frac{\binom{M}{N}}{2^M}.
\end{equation}
At fixed $N$, its large-basis behavior is
\begin{equation}
    g_N^{\mathrm{F}}(M)\sim\frac{M^N}{N!\,2^M}\longrightarrow 0 \qquad \text{as} \qquad M\longrightarrow\infty.
\end{equation}
It contrasts qualitatively with that found in first
quantization. Although the relative size of the physical sector
vanishes in the second-quantized Fock space, it approaches the finite,
nonzero value $1/N!$ in the first-quantized tensor-product space [see Eq.~(\ref{eq:1stQ_asymptotic})].

\begin{figure}
	\centering
	\includegraphics[width=1\columnwidth]{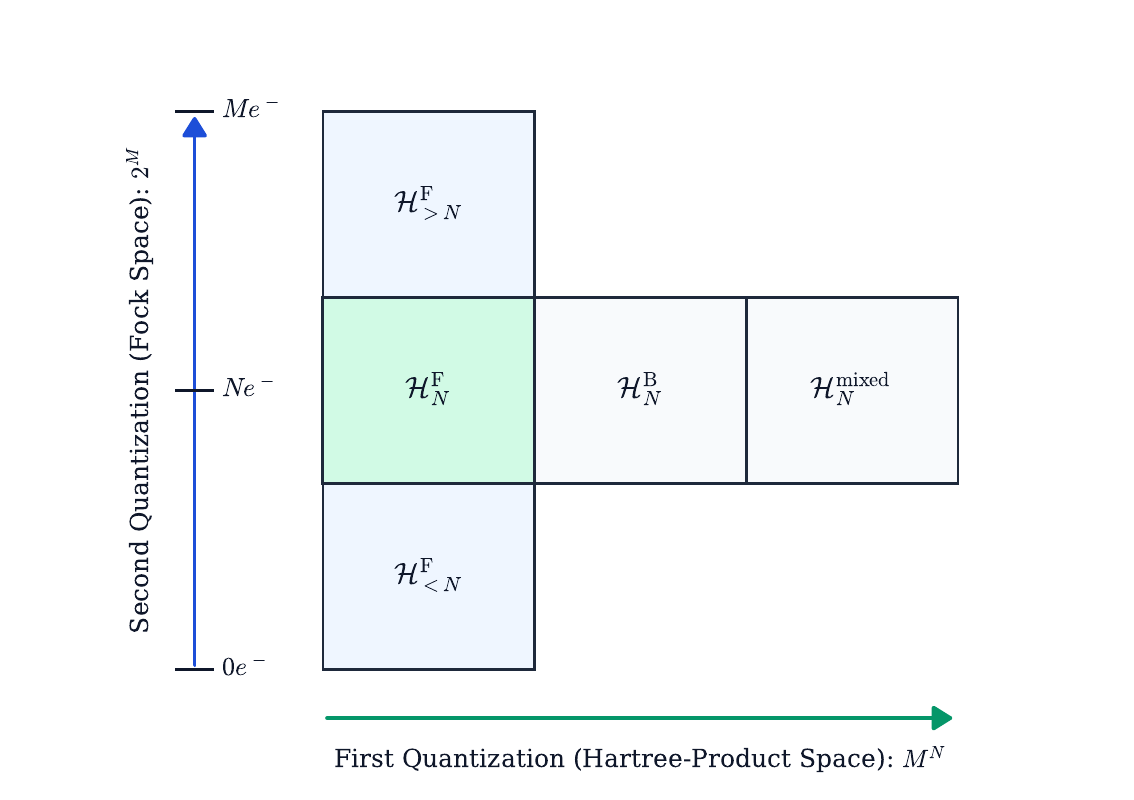}
	\caption{Intersecting set representation of the physical $N$-electron Slater-determinant space $\mathcal{H}_N^{\mathrm{F}} = \mathcal{H}_N \cap \mathcal{F}_M^{\mathrm{F}}$ (shaded in green, dimension $\binom{M}{N}$). 
		(Vertical strip) The second-quantized Fock space $\mathcal{F}_M^{\mathrm{F}}$ (dimension $2^M$). (Horizontal strip) The first-quantized Hartree-product space $\mathcal{H}_N$ (dimension $M^N$).}
	\label{fig:qubit_space_compare}
\end{figure}

As shown in Figure ~\ref{fig:qubit_space_compare}, this particular physical sector (Slater determinants) of size $\binom{M}{N}$ is precisely where the mathematical intersection occurs between two representations:
\begin{equation}	
	\mathcal{H}_N^{\mathrm{F}} = \mathcal{H}_N \cap \mathcal{F}_M^{\mathrm{F}},	
\end{equation}
with $\mathcal{H}_N$ representing the first-quantization tensor-product Hilbert space (Hartree products) of size $M^N$, and $\mathcal{F}_M^{\mathrm{F}}$ representing the second-quantization Fock space of size $2^M$.

More quantitatively, the ratio between the relative sizes of the physical sector in the two representations is exactly
\begin{equation}
\frac{f_N^{\mathrm{F}}(M)}
     {g_N^{\mathrm{F}}(M)}
=
\frac{2^M}{M^N}
=
\exp\!\left(
M\ln 2-N\ln M
\right).
\end{equation}
At fixed $N$, the linear term $M\ln 2$ eventually dominates the
logarithmic term $N\ln M$ in the exponent, and thus
\begin{equation}
\frac{f_N^{\mathrm{F}}(M)}
     {g_N^{\mathrm{F}}(M)}
\longrightarrow
\infty
\qquad
\text{as}
\qquad
M\longrightarrow\infty,
\end{equation}
growing exponentially with $M$, up to the polynomial factor $M^{-N}$.

Thus, at fixed $N$, the physical $N$-electron sector $\mathcal{H}_N^{\mathrm{F}}$ occupies an asymptotically much larger fraction of the first-quantized tensor-product space $\mathcal{H}_N$ than of the second-quantized Fock space $\mathcal{F}_M^{\mathrm{F}}$ as the one-particle basis is enlarged. This points to a structural advantage of first quantization in the dilute regime $N\ll M$, which is of primary interest to the potential applications of the present work.

\subsection{Second vs. First quantization encoding on quantum computers}
\label{sec:second_vs_first}

A natural basis of the fermionic Fock space is provided by the
occupation-number vectors (ONVs),
\begin{equation}
\ket{\mathbf{n}}
\equiv
\ket{n_1 n_2 \cdots n_M},
\qquad
n_p\in\{0,1\},
\end{equation}
where $n_p$ specifies the occupation of the spin-orbital $\chi_p$.
Starting from the vacuum state, an ONV can be constructed as
\begin{equation}
\ket{n_1 n_2 \cdots n_M}
=
\left(\hat{a}_1^\dagger\right)^{n_1}
\left(\hat{a}_2^\dagger\right)^{n_2}
\cdots
\left(\hat{a}_M^\dagger\right)^{n_M}
\ket{\varnothing},
\end{equation}
where a fixed ordering of the spin-orbitals has been adopted according
to a chosen convention, often consistent with the canonical
orbital-energy ordering underlying the \textit{Aufbau} principle in a
preliminary Hartree--Fock calculation, or with the spatial ordering of
the sites supporting localized orbitals in a one-dimensional lattice.

The total number of electrons associated with an ONV is
$N
=
\sum_{p=0}^{M-1} n_p.
$
For a given set of occupied spin-orbitals
$p_1<p_2<\cdots<p_N$, the corresponding ONV can equivalently be
written as
\begin{equation}
\ket{\mathbf{n}}
=
\hat{a}_{p_1}^\dagger
\hat{a}_{p_2}^\dagger
\cdots
\hat{a}_{p_N}^\dagger
\ket{\varnothing}.
\end{equation}
Thus, the ONVs satisfying
$\sum_{p=0}^{M-1}n_p=N$ form a basis of the fixed-$N$ sector
$\mathcal{H}_N^{\mathrm{F}}$ of the fermionic Fock space.
This sector is naturally isomorphic to the first-quantized
antisymmetric $N$-electron Hilbert space
$\mathcal{H}_N^{\mathrm{F}}$, with each ONV corresponding uniquely to
the Slater determinant built from the same set of occupied
spin-orbitals,
\begin{equation}
\ket{n_1 n_2 \cdots n_M}
\longleftrightarrow
\frac{1}{\sqrt{N!}}
\det\!\left[
\chi_{p_i}(j)
\right]_{i,j=1}^{N}.
\end{equation}

This ONV--Slater-determinant isomorphism provides the
direct correspondence between the first- and second-quantized
representations of the physical $N$-electron Hilbert space
$\mathcal{H}_N^{\mathrm{F}}$, of dimension $\binom{M}{N}$.
In standard
electronic-structure terminology, this is the full
configuration-interaction (FCI) space associated with the chosen
one-body basis of spin-orbitals.

The larger spaces $\mathcal{H}_N$ and $\mathcal{F}_M^{\mathrm{F}}$
contain different types of additional states: the former includes
nonfermionic permutation-symmetry sectors at fixed particle number
$N$, whereas the latter contains only fermionic states but includes
all particle-number sectors from $0$ to $M$. Accordingly, an explicit
wavefunction representation in these spaces involves, respectively,
$M^N$ and $2^M$ CI coefficients (\textit{a priori} complex; often real in practice), with the physical constraints
imposing relations among them or forcing CI coefficients outside the
physical sector to vanish. In contrast, an FCI expansion at fixed
$N$ involves $\binom{M}{N}$ independent CI coefficients (in the absence
of any additional spin restrictions, which can be achieved through the introduction of the so-called configuration-state functions, beyond the scope of the present work). These classical storage
requirements should be distinguished from the quantum-register
requirements discussed below.

\subsubsection{Qubit registers: occupation-number vectors vs. Hartree-product binary encoding}
\label{sec:qubit_encoding_1st_2nd}

Let us now turn explicitly to quantum-computing representations of the
same problem. The quantum-register requirements follow a different
scaling from the classical-memory requirements. In first quantization,
the spin-orbital label associated with each of the $N$ particle
degrees of freedom can take one of $M$ possible values. Using a binary
encoding of the spin-orbital label, the one-particle Hilbert space
$\mathcal{H}_1\cong\mathbb{C}^{M}$ can be embedded into a register of
$m
=
\left\lceil
\log_2 M
\right\rceil$
qubits.
More explicitly, to each spin-orbital $\chi_p$, with
$p=0,\ldots,M-1$, we associate the integer label $p$
and the corresponding $m$-qubit binary encoding is
\begin{equation}
\label{eq:orbital_qubit_1st}
\begin{aligned}
\chi_p
&\longleftrightarrow
\ket{p}
\equiv
\ket{b_{m-1}\cdots b_1 b_0},
\\
p
&=
\sum_{k=0}^{m-1}2^k b_k,
\qquad
b_k\in\{0,1\}.
\end{aligned}
\end{equation}
Accordingly, a Hartree product is represented by the tensor product
of $N$ such $m$-qubit registers,
\begin{equation}
\label{eq:HP_qubits}
\chi_{p_1}(1)\cdots\chi_{p_N}(N)
\longleftrightarrow
\ket{p_1}_1\otimes\cdots\otimes\ket{p_N}_N.
\end{equation}
The full $N$-particle tensor-product space spanned by the Hartree
products can thus be encoded using
\begin{equation}
Q_{\mathrm{1st}}
=
Nm
=
N
\left\lceil
\log_2 M
\right\rceil
\end{equation}
qubits.
The corresponding computational Hilbert space has dimension
\begin{equation}
2^{Q_{\mathrm{1st}}}
=
2^{N\lceil\log_2 M\rceil}
=
\left(2^{\lceil\log_2 M\rceil}\right)^N
\geq
M^N
=
\dim\mathcal{H}_N,
\end{equation}
where equality holds if and only if $M$ is a power of two. Otherwise, the computational Hilbert space contains basis states involving
binary labels that do not correspond to physical spin-orbitals. This encoding-induced enlargement is distinct from the presence of
nonfermionic permutation-symmetry sectors within $\mathcal{H}_N$ itself. These unused binary labels may be accommodated by extending
the Hamiltonian to the enlarged computational space with vanishing matrix elements outside the physical encoding, or they may be
energetically excluded through an appropriate penalty term, as discussed below. 
Alternatively, using $N$ qudits of dimension $M$ would 
exactly span the dimension of $\mathcal{H}_N$.
As $M$ can be very large in practice, we can also consider qudits of dimension $d<M$ 
such that $Q_{\rm 1st}
= N\ceil{\log_d(M)}$ rather than $N\ceil{\log_2(M)}$, where a realistic value of $d$ is chosen to reduce the number of unused labels.

In contrast, in second quantization, the fermionic Fock basis is naturally represented by the ONVs defined above, $\ket{\mathbf{n}}=\ket{n_1n_2\cdots n_M}$, with $n_p\in\{0,1\}$. Since each spin-orbital occupation is represented by one qubit, the
full fermionic Fock space thus requires
\begin{equation}
Q_{\mathrm{2nd}}
=
M
\end{equation}
qubits. In this case,
\begin{equation}
2^{Q_{\mathrm{2nd}}}
=
2^M
=
\dim\mathcal{F}_M^{\mathrm{F}},
\end{equation}
so that the computational Hilbert space of the $M$-qubit register
exactly matches the full fermionic Fock space.

\subsubsection{Resource comparison}

As shown above, neither second quantization nor traditional log-encoding
first quantization is universally optimal in terms of register resource requirements. Indeed, the respective register sizes, $Q_{\mathrm{2nd}}=M$ and $Q_{\mathrm{1st}}=N\left\lceil\log_2 M\right\rceil$, favor one or the other depending on the values of $N$ and $M$.
Let us compare these requirements quantitatively.

First quantization requires fewer qubits than second quantization whenever
$N\left\lceil\log_2 M\right\rceil
<
M$,
and vice versa when the inequality is reversed. Neglecting the integer constraint on $N$ and the ceiling function, and introducing the filling fraction $\nu \equiv N/M$, the crossover occurs approximately at $\nu_{\mathrm{c}} \simeq 1 / \log_2 M$. This crossover filling fraction depends explicitly on $M$ and is thus non-universal; increasing $M$ shifts the crossover toward progressively lower filling fractions. This can also be expressed through the qubit-requirement ratio
\begin{equation}
R_Q
\equiv
\frac{Q_{\mathrm{1st}}}{Q_{\mathrm{2nd}}}
=
\nu\left\lceil\log_2 M\right\rceil
\simeq
\frac{\nu}{\nu_{\mathrm{c}}},
\end{equation}
where $R_Q < 1$ indicates that first quantization requires fewer qubits, whereas $R_Q > 1$ favors second quantization ($R_Q = 1$ at the crossover).

From a practical perspective, for a fixed electron number $N$, how large must $M$ become before first quantization requires fewer qubits? Neglecting the ceiling function, the large-basis crossover $M_{\mathrm{c}}(N)$ satisfies $N\log_2 M_{\mathrm{c}}(N) = M_{\mathrm{c}}(N)$. Inverting this equation via the lower real branch of the Lambert $W$ function ($W_{-1}$) yields the large real solution
\begin{equation}
M_{\mathrm{c}}(N)
=
-\frac{N}{\ln 2}
W_{-1}\!\left(
-\frac{\ln 2}{N}
\right).
\end{equation}
In the large-$N$ limit, the asymptotic expansion gives
\begin{equation}
M_{\mathrm{c}}(N)
\sim
\frac{N}{\ln 2}
\left[
\ln\!\left(\frac{N}{\ln 2}\right)
+
\ln\ln\!\left(\frac{N}{\ln 2}\right)
\right]
=
\mathcal{O}\!\left(N\ln N\right).
\end{equation}
This asymptotic scaling shows that the basis size required to reach the crossover grows slightly faster than linearly with $N$. Beyond $M > M_{\mathrm{c}}(N)$, second-quantized requirements grow linearly ($Q_{\mathrm{2nd}} = M$), whereas first-quantized binary requirements grow only logarithmically ($Q_{\mathrm{1st}} = N\lceil\log_2 M\rceil$), making first quantization increasingly advantageous in the large-basis regime ($M \gg N$).

As numerical illustrations, Table~\ref{tab:qubit_crossover_N10} shows the crossover between $M=32$ and $M=64$ for $N=10$, while Table~\ref{tab:qubit_crossover_N100} demonstrates the shift between $M=512$ and $M=1024$ for $N=100$.

\begin{table}
\centering
\caption{Qubit requirements for first- and second-quantized representations at fixed $N=10$.}
\label{tab:qubit_crossover_N10}
\begin{tabular}{cccccc}
\hline\hline
$M$ & $\nu$ & $Q_{\mathrm{1st}}$ & $Q_{\mathrm{2nd}}$ & $R_Q$ & Most qubit-efficient \\
\hline
16  & 0.625 & 40 & 16  & 2.500 & 2nd q. \\
32  & 0.313 & 50 & 32  & 1.563 & 2nd q. \\
\hline
64  & 0.156 & 60 & 64  & 0.938 & 1st q. \\
128 & 0.078 & 70 & 128 & 0.547 & 1st q. \\
256 & 0.039 & 80 & 256 & 0.313 & 1st q. \\
512 & 0.020 & 90 & 512 & 0.176 & 1st q. \\
\hline\hline
\end{tabular}
\end{table}

\begin{table}
\centering
\caption{Qubit requirements for first- and second-quantized representations at fixed $N=100$.}
\label{tab:qubit_crossover_N100}
\begin{tabular}{cccccc}
\hline\hline
$M$ & $\nu$ & $Q_{\mathrm{1st}}$ & $Q_{\mathrm{2nd}}$ & $R_Q$ & Most qubit-efficient \\
\hline
128  & 0.781 & 700  & 128  & 5.469 & 2nd q. \\
256  & 0.391 & 800  & 256  & 3.125 & 2nd q. \\
512  & 0.195 & 900  & 512  & 1.758 & 2nd q. \\
\hline
1024 & 0.098 & 1000 & 1024 & 0.977 & 1st q. \\
2048 & 0.049 & 1100 & 2048 & 0.537 & 1st q. \\
4096 & 0.024 & 1200 & 4096 & 0.293 & 1st q. \\
\hline\hline
\end{tabular}
\end{table}

For the specific systems investigated in the present work ($N=2, 3,$ and $4$), the discrete crossover occurs at $M_{\mathrm{c}} = 6, 12,$ and $20$ spin-orbitals, corresponding to complete active spaces $\text{CAS}(2,3)$, $\text{CAS}(3,6)$, and $\text{CAS}(4,10)$, respectively. These represent dilute filling fractions ($\nu = 1/3, 1/4,$ and $1/5$) well below half-filling ($\nu = 1/2$). At half-filling, first quantization never provides a qubit advantage for $M \ge 3$, since $R_Q = \frac{1}{2}\lceil\log_2 M\rceil \ge 1$.
In our numerical analysis reported below, the number of spin-orbitals is $M=2$ and $M = 8$ for H$_2$ with the minimal STO-3G basis and the 6-31G basis, $M=6$ for H$_3$ with the STO-3G basis and $M=8$ for H$_4$ with the STO-3G basis.
In this regime, except for H$_2$ with the 6-31G basis, the number of qubits within second quantization is less than the number of qubits within first quantization. 
Thus, the present numerical investigation serves as a proof-of-concept illustration of the feasibility of using soft penalty operators within first quantization, rather than showing an advantage over second quantization.

This highlights a fundamental connection to electron correlation regimes: strong static correlation is typically captured in compact active spaces near half-filling, whereas dynamic correlation requires expansive virtual-orbital spaces ($N \ll M$). 
For instance,
large basis sets are usually required to achieve sufficient accuracy, such as in the QUEST database where the aug-cc-pVTZ basis is used~\cite{loos2025quest}.
In this database, the benzoxadiazole molecule
has 62 electrons and 506 spatial-orbitals (1012 spin-orbitals),
thus requiring 1012 qubits in second quantization against 620 in first quantization, leading to $R_Q \approx 0.613$.
Finally, it should be emphasized that resource comparisons based strictly on register dimensions do not dictate total algorithmic cost. Overall performance depends equally on state preparation, Hamiltonian simulation strategies, and quantum circuit architecture.

\section{Hamiltonian constraints implemention}
\label{sec:penalty}

\subsection{Penalty-based sector selection}

Two main techniques may be applied in variational calculations. 
The first technique involves the choice of a variational ansatz whose states stay invariant in the desired physical sector during circuit variation. This requires that the initial reference state be in the desired sector, and the set of symmetry-preserving gate operations should be performed ~\cite{horiba2024construction,gard2020efficient,seki2020symmetry}. 
The second technique involves modifying the objective Hamiltonian so as to energetically penalize unwanted sectors. The second method is considered in the present work and avoids the need to restrict the variational ansatz explicitly to the target sector. In contrast to symmetry-preserving ansatz methods, this approach does not impose symmetry preservation requirements on the variational circuit. Hence, it enables the application of more general ansatz structures such as the HEAs, which are primarily based on the connectivity architecture of the quantum processor and the native gates and do not necessarily preserve the particle-exchange antisymmetry even if initialized by an antisymmetric state.

The effective Hamiltonian then takes the general form
\begin{equation}
\hat{H}_{\mathrm{eff}}
=
\hat{H}
+
\hat{H}_{\mathrm{pen}}.
\end{equation}
For an exact symmetry of the original Hamiltonian, the penalty
operator can be chosen to commute with $\hat{H}$,
\begin{equation}
\left[
\hat{H},
\hat{H}_{\mathrm{pen}}
\right]
=
0,
\end{equation}
and to vanish within the target sector while having positive
eigenvalues in the unwanted sectors. In this case, the penalty does
not mix the symmetry sectors of $\hat{H}$ but shifts upward the
energies associated with the unwanted sectors, while leaving those
of the target sector unchanged. For a sufficiently large penalty
strength, the desired sector can thereby be made the lowest-energy
sector of $\hat{H}_{\mathrm{eff}}$.

A familiar example is particle-number conservation, sometimes used in the second quantization representation. 
If a state with
$N$ particles is the objective, one may introduce
\begin{equation}
\hat{H}_{N}
=
\lambda_N
\left(
\hat{N}-N\hat{1}
\right)^2,
\qquad
\lambda_N>0.
\end{equation}
Similarly, a prescribed total-spin sector can be selected through
\begin{equation}
\hat{H}_{S}
=
\lambda_S
\left[
\hat{\mathbf{S}}^2
-
S(S+1)\hat{1}
\right]^2,
\qquad
\lambda_S>0,
\end{equation}
and, when required, a particular spin projection can be selected by
\begin{equation}
\hat{H}_{M_S}
=
\lambda_{M_S}
\left(
\hat{S}_z-M_S\hat{1}
\right)^2,
\qquad
\lambda_{M_S}>0.
\end{equation}
Such penalty terms are particularly useful in variational quantum
eigensolver approaches, where they allow symmetry constraints to be
incorporated directly into the objective Hamiltonian rather than
enforced through the explicit construction of a symmetry-adapted
ansatz~\cite{Ryabinkin2019,Kuroiwa2021}.

In second quantization, fermionic antisymmetry is already built into
the Fock-space representation, and penalties of this type can
therefore be used to select sectors characterized by additional
quantum numbers such as $N$, $S$, or $M_S$. In the unconstrained first-quantized tensor-product space $\mathcal{H}_N=\mathcal{H}_1^{\otimes N}$ considered here, however,
fermionic antisymmetry itself must also be enforced. As discussed
above, this space decomposes into fermionic, bosonic, and
mixed permutation-symmetry sectors. The same penalty principle can
thus be applied directly to permutation symmetry, which is the subject of the following subsections.
However, the particle-number symmetry is no longer an issue, since it is hardwired to the actual number of physical registers.

\subsection{First quantization Hamiltonians and wavefunction representation}
\label{sec:Elec-Rep}

In the first-quantization formalism, the general $N$-electron Hamiltonian is written as
\begin{equation}	
	\hat{H}	
	=	
	\sum_{i=1}^{N}\hat{h}(i)	
	+	
	\frac{1}{2}	
	\sum_{\substack{i,j=1\\ i\neq j}}^{N}	
	\hat{v}(i,j),	
	\label{eq:gen_H}	
\end{equation}
where $\hat{h}(i)$ is the one-electron operator acting on the particle $i$, and $\hat{v}(i,j)$ is the two-electron interaction operator acting on particles $i$ and $j$, with $\hat{v}(i,j)=\hat{v}(j,i)$.
By working in a finite basis of $M$ spin-orbitals, this Hamiltonian can be expressed in terms of single-particle outer products ~\cite{RevModPhys.92.015003, ayral2023quantum, georges2025quantum},
\begin{equation}
	\begin{aligned}		
		\hat{H} &=		
		\sum_{i=1}^{N} \sum_{p,q=0}^{M-1}		
		h_{pq}\, (|\chi_p\rangle \langle \chi_q|)_i  \\		
		&\quad + \frac{1}{2}		
		\sum_{\substack{i,j=1 \\ i\neq j}}^{N}		
		\sum_{p,q,r,s=0}^{M-1}		
		v_{pqrs}\,		
		(|\chi_p\rangle \langle \chi_r|)_i		
		(|\chi_q\rangle \langle \chi_s|)_j.		
	\end{aligned}	
	\label{eq:firstq_H}	
\end{equation}
Eq.~\eqref{eq:firstq_H} differs from second quantization by the sum over $N$ electrons and dyadic (ket-bra) operators.
However, second quantization is defined in the Fock space, using creation and annihilation operators $\lbrace \hat{a}_p^\dagger, \hat{a}_p \rbrace$ to impose antisymmetry and to conserve each fixed-$N$ subspace through $[\hat{H}, \hat{N}] = 0$. Without the use of creation and annihilation operators, the many-body wavefunction within the first-quantized approach must fulfill the antisymmetry conditions and can be expanded in terms of the sum of Slater determinants as
\begin{equation}	
	|\Psi\rangle = \sum_{0 \leq p_1 < \cdots < p_N < M} c_{p_1\cdots p_N} \, |\Phi_{p_1\cdots p_N}\rangle,
\end{equation}
where $c_{p_1\cdots p_N} \in \mathbb{C}$ are coefficients, and  each $N$-electron Slater determinant $|\Phi_{p_1\cdots p_N}\rangle$ built from the single-particle spin-orbitals $\{|\chi_{p_1}\rangle, \ldots, |\chi_{p_N}\rangle\}$ is antisymmetrized as in Eq.~\eqref{eq:slaterdet}.
Alternatively, the generic $N$-electron wavefunction may be represented in terms of the sum of $n$-qubit computational basis states for each electron:
\begin{equation}		
	|\Psi\rangle = \sum_{p_1,\ldots,p_N = 0}^{M-1} C_{p_1,\ldots,p_N} \, |p_1\rangle \otimes \cdots \otimes |p_N\rangle,		
	\label{eq:gen_wavefunc}		
\end{equation}
where $|p_i\rangle \in (\mathbb{C}^2)^{\otimes m}$ 
according to Eqs.~(\ref{eq:orbital_qubit_1st}) and (\ref{eq:HP_qubits}),
where
$m = \lceil\log_2 M\rceil$ such that $n = Nm$ is the total number of qubits needed to represent the $N$-electron wavefunction. 

\begin{figure}
	\centering	
	\includegraphics[width=1.0\columnwidth]{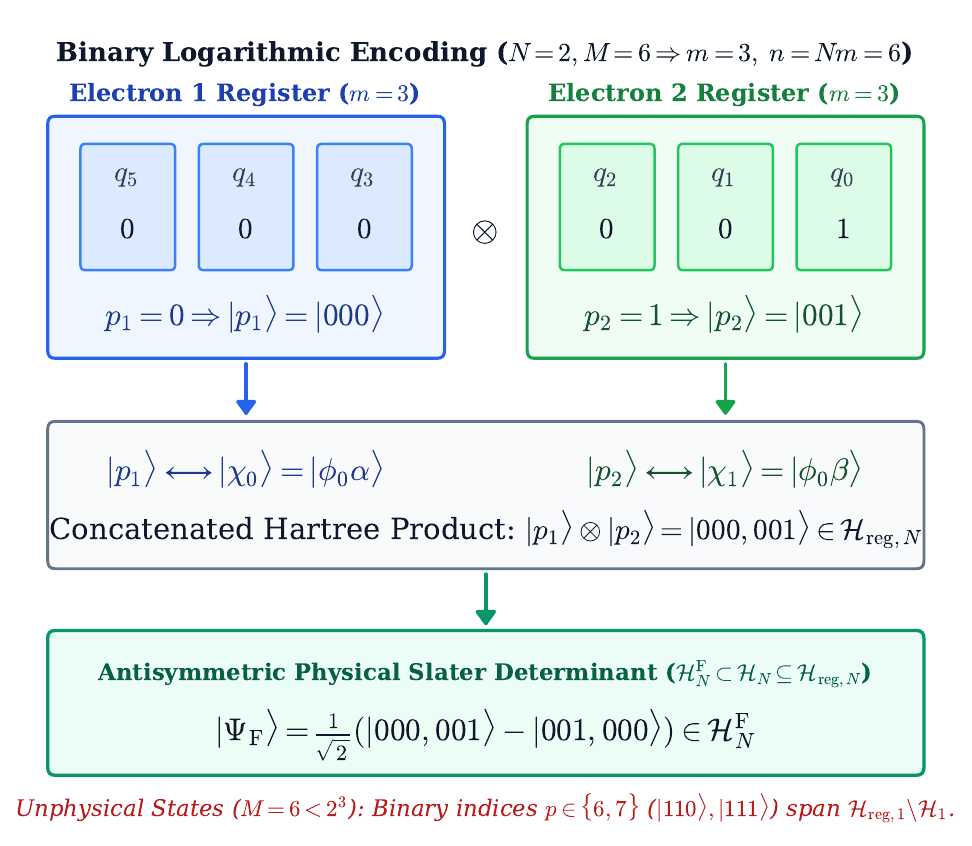}	
	\caption{A schematic illustration of the binary logarithmic first quantization encoding for $N=2$ electrons occupying $M=6$ spin-orbitals ($m = \lceil\log_2 M\rceil = 3$ qubits per electron register, $n = Nm = 6$ total qubits).}	
	\label{fig:log_encoding_illustration}	
\end{figure}

For $|\Psi\rangle$ to reside in the physical space $\mathcal{H}_N^{\mathrm{F}}$, its coefficients should satisfy the antisymmetric condition for any exchange of orbital indices:
\begin{equation}		
	C_{\ldots, p_i, \ldots, p_j, \ldots} = -C_{\ldots, p_j, \ldots, p_i, \ldots}, \qquad \forall\, i \neq j.		
	\label{eq:coeff_antisym}
\end{equation}
An illustration of this encoding is shown in Fig.~\ref{fig:log_encoding_illustration} for a case of $N=2$ electrons in $M=6$ spin-orbitals ($m=3$ qubits per electron, $n=6$ total qubits). The binary register states $|000\rangle$ ($p_1=0$) and $|001\rangle$ ($p_2=1$) encode the spin-orbitals $|\chi_0\rangle = |\phi_0\alpha\rangle$ and $|\chi_1\rangle = |\phi_0\beta\rangle$, respectively, giving the Hartree product state $|000,001\rangle \in \mathcal{H}_{\mathrm{reg}, N}$, where $\mathcal{H}_{\mathrm{reg}, N}$ is the full computational register space. Enforcing antisymmetry yields the normalized physical Slater determinant $|\Psi_{\mathrm{F}}\rangle = \frac{1}{\sqrt{2}}(|000,001\rangle - |001,000\rangle) \in \mathcal{H}_N^{\mathrm{F}}$. It is important to emphasize that
 $\mathcal{H}_{\mathrm{reg}, N}$ might include unused binary indexes:
 for the cases where $M$ is not an exact power of two ($M < 2^m$), there are $2^m - M$ unphysical states per electron (e.g., $|110\rangle$ and $|111\rangle$ for $M=6$).
They can be energetically suppressed by a penalty operator, as shown later in Sec.~\ref{sec:bin}.

To map first-quantized operators into the complete $n$-qubit register, the transition operator is expressed as:
\begin{equation}		
	\hat{T}_{p,r}^{(i)}		
	=
	\hat{I}^{\otimes m(i-1)}		
	\otimes		
	\left(|p\rangle\langle r|\right)_i		
	\otimes		
	\hat{I}^{\otimes m(N-i)},		
	\label{eq:projmap}		
\end{equation}
Eq.~\eqref{eq:projmap} can be expanded and decomposed into a single-qubit Pauli basis $\{\hat{I}, \hat{X}, \hat{Y}, \hat{Z}\}$ as:
\begin{align}		
	|0\rangle\langle 0| &= \frac{1}{2}\left(\hat{I}+\hat{Z}\right), &	
	|1\rangle\langle 1| &= \frac{1}{2}\left(\hat{I}-\hat{Z}\right), \label{eq:pauli_diag} \\		
	|0\rangle\langle 1| &= \frac{1}{2}\left(\hat{X}+i\hat{Y}\right), &		
	|1\rangle\langle 0| &= \frac{1}{2}\left(\hat{X}-i\hat{Y}\right). \label{eq:pauli_offdiag}		
\end{align}
Substituting Eq.~\eqref{eq:projmap} into the one- and two-electron terms of the first-quantized electronic Hamiltonian $\hat{H}$ for all spin-orbital integer indices, a sum of Pauli strings of $n$ qubits is obtained:
\begin{equation}	
	\hat{H} = \sum_{\alpha} c_\alpha \hat{\mathcal{P}}_\alpha, \qquad \hat{\mathcal{P}}_\alpha \in \{\hat{I}, \hat{X}, \hat{Y}, \hat{Z}\}^{\otimes n},	
\end{equation}
Unlike the Jordan-Wigner transformation, this binary mapping does not involve fermionic creation or annihilation operators; however, the fermionic antisymmetry is imposed entirely through the permutation symmetry of the coefficient tensor $C_{p_1,\dots,p_N}$, which we stabilize using our operator-level constraint terms derived in Sec.~\ref{sec:perm_penalty}. 
Explicitly enforcing $C_{p_1,\dots,p_i,p_j\dots,p_N}=-C_{p_1,\dots,p_j,p_i\dots,p_N}$ on a quantum circuit (e.g., a sort network) will require a minimum of $O(N \log N \log M)$ controlled swap gates and typically involves additional ancilla registers $\mathcal{O}(N\log^2 N\log M)$ ~\cite{Berry2018}. Even recent recursive algorithms require ancilla qubits, typically scaling as $O(\sqrt{M})$ or higher depending on the method, with a T-gate count of $\mathcal{O}(N^2\sqrt{M})$ ~\cite{rule2026recursive}. This complexity motivates the soft-penalty approach adopted in the present work, which completely avoids both the antisymmetrization circuit and these extra ancilla registers.

\subsection{Permutation-Symmetry Penalty}\label{sec:perm_penalty}

The electronic Hamiltonian is permutation invariant, i.e., it does not distinguish between identical particles; its eigenstates can be characterized by the permutation-symmetry sectors of the symmetric group $S_N$. A variational optimization algorithm performed in the unconstrained first-quantized tensor-product Hilbert space $\mathcal{H}_N=\mathcal{H}_1^{\otimes N}$, governed by the Schur--Weyl duality \cite{weyl1946classical}, is not guaranteed to reach the physical fermionic sector. Permutation invariance does not generally lead to any energetic ordering of the bosonic, fermionic, and mixed-symmetry sectors. Hence, a permutation-symmetry penalty needs to be introduced to leave the totally antisymmetric fermionic sector $\mathcal{H}_N^{\mathrm{F}}$ unchanged while energetically shifting the bosonic and mixed-symmetry sectors upward. The other option, not used here, is to use explicit projectors onto the desired antisymmetric variational manifold (for example via Young symmetrizers or quantum sorting networks)~\cite{Abrams1997, Berry2018,horiba2024construction, stetcu2025antisymmetrization}.

The relevant symmetry operators are the particle-exchange operators $\hat{P}_{ij}$ representing the exchange of $(i, j)\in S_N$. Their action on any many-body wavefunction $\Psi$ is defined by exchanging the particle degrees of freedom (spatial and spin),
\begin{equation}
	\left(
	\hat{P}_{ij}\Psi
	\right)
	(\ldots,i,\ldots,j,\ldots)
	=
	\Psi(\ldots,j,\ldots,i,\ldots).
\end{equation}
In the Hartree-product basis, the same operation can equivalently be viewed as exchanging the spin-orbitals assigned to particle labels $i$ and $j$,
\begin{equation}
	\hat{P}_{ij}
	\bigl[
	\cdots\chi_{p_i}(i)\cdots\chi_{p_j}(j)\cdots
	\bigr]
	=
	\cdots\chi_{p_j}(i)\cdots\chi_{p_i}(j)\cdots .
\end{equation}
Within our binary encoding, exchanging electrons $i$ and $j$ corresponds directly to swapping the complete qubit-registers $|p_i\rangle$ and $|p_j\rangle$:
\begin{equation}
	\hat{P}_{ij} \left( \cdots \otimes |p_i\rangle \otimes \cdots \otimes |p_j\rangle \otimes \cdots \right)
	=
	\cdots \otimes |p_j\rangle \otimes \cdots \otimes |p_i\rangle \otimes \cdots .
\end{equation}
Extending this action by linearity to the general register expansion in Eq.~\eqref{eq:gen_wavefunc} and relabeling the dummy summation indices $p_i \leftrightarrow p_j$ yields:
\begin{equation}
	\hat{P}_{ij} |\Psi\rangle = \sum_{p_1,\ldots,p_N = 0}^{M-1} C_{\ldots, p_j, \ldots, p_i, \ldots} \, |p_1\rangle \otimes \cdots \otimes |p_N\rangle.
\end{equation}
Consequently, enforcing the fermionic antisymmetry condition $\hat{P}_{ij}|\Psi\rangle = -|\Psi\rangle$ recovers the exact index-antisymmetry constraint on the coefficient tensor $C_{p_1,\ldots,p_N}$ introduced in Eq.~\eqref{eq:coeff_antisym}.

For a system of two spin-$1/2$ degrees of freedom, the exchange operation has historically been described by the Dirac exchange operator \cite{jeudy2024generalized, dirac1929quantum},
\begin{equation}
	\hat{P}_{12}^{\mathrm{spin}}
	=
	\frac{1}{2}\left( \hat{1} + \vec{\sigma}_1 \cdot \vec{\sigma}_2 \right)
	=
	\begin{pmatrix}
		1 & 0 & 0 & 0 \\
		0 & 0 & 1 & 0 \\
		0 & 1 & 0 & 0 \\
		0 & 0 & 0 & 1
	\end{pmatrix},
\end{equation}
where $\vec{\sigma}_1 \cdot \vec{\sigma}_2 = \sigma_1^x \otimes \sigma_2^x + \sigma_1^y \otimes \sigma_2^y + \sigma_1^z \otimes \sigma_2^z$. This operator satisfies $(\hat{P}_{12}^{\mathrm{spin}})^2 = \hat{1}$ and maps opposite spin states via $\hat{P}_{12}^{\mathrm{spin}}|\uparrow \downarrow\rangle = |\downarrow \uparrow\rangle$. However, the Dirac spin-exchange representation constitutes only the spin part of the full particle transposition. For two electrons, the physical particle-exchange operator acts on both spatial and spin degrees of freedom, factorizing as $\hat{P}_{12} = \hat{P}_{12}^{\mathrm{spatial}} \otimes \hat{P}_{12}^{\mathrm{spin}}$. For $N=2$, the class sum of transpositions reduces simply to $\hat{C}_{S_2} = \hat{P}_{12}$.

For arbitrary $N\geq 2$, the corresponding central operator for
characterizing the permutation-symmetry sectors of $S_N$
is the class sum of all transpositions,
\begin{equation}
	\hat{C}_{S_N}
	=
	\sum_{1\leq i<j\leq N}
	\hat{P}_{ij}.
\end{equation}
Because the transpositions form a conjugacy class of $S_N$,
$\hat{C}_{S_N}$ belongs to the center of the group algebra
and therefore acts as a scalar within each isotypic
permutation-symmetry sector,
\begin{equation}
	\hat{C}_{S_N}
	\ket{\Psi^{[\lambda]}}
	=
	c_{[\lambda]}
	\ket{\Psi^{[\lambda]}}.
\end{equation}
Let us recall that the inequivalent irreps of $S_N$
are in one-to-one correspondence with the integer partitions
of $N$ and are labeled by $[\lambda]$.

For an integer partition
$\lambda=(\lambda_1,\lambda_2,\ldots)\vdash N$
(where the $\lambda_i$ are non-negative integers
such that $\lambda_1\geq\lambda_2\geq\cdots$
and $\sum_{i\geq1}\lambda_i=N$),
the eigenvalue of $\hat{C}_{S_N}$ in the corresponding
isotypic sector $[\lambda]$ is
\begin{equation}
	c_{[\lambda]}
	=
	\frac{1}{2}
	\sum_{i\geq1}
	\lambda_i
	\left(
	\lambda_i-2i+1
	\right).
\end{equation}

In particular, the totally symmetric and totally antisymmetric
sectors are associated with the two extreme partitions
$\lambda=(N)$ and $\lambda=(1^N)$, respectively.
Their eigenvalues are
\begin{equation}
	c_{[N]}
	=
	\frac{N(N-1)}{2},
	\qquad
	c_{[1^N]}
	=
	-\frac{N(N-1)}{2}.
\end{equation}

Since $c_{[1^N]}$ is the lowest eigenvalue of the class sum
among all irreps of $S_N$, the shifted operator
$\hat{C}_{S_N}-c_{[1^N]}\hat{1}$ is positive semidefinite
and vanishes precisely in the totally antisymmetric sector.
A fermionic permutation-symmetry penalty may thus be defined as
\begin{equation}
	\begin{aligned}
		\hat{H}_{\mathrm{perm}}
		&=
		\rho_{\mathrm{perm}}
		\left(
		\hat{C}_{S_N}
		-
		c_{[1^N]}\hat{1}
		\right) \\
		&=
		\rho_{\mathrm{perm}}
		\sum_{1\leq i<j\leq N}
		\left(
		\hat{1}+\hat{P}_{ij}
		\right),
		\qquad
		\rho_{\mathrm{perm}}>0.
	\end{aligned}
\end{equation}

In this work, we penalize violations of fermionic
antisymmetry by expressing the permutation-symmetry penalty
as a sum of local Hermitian projectors acting on pairs of
electron registers.
For any pair of electron registers $i<j$,
the symmetric subspace is spanned by the states
\begin{equation}
	\ket{p,p},\qquad
	\ket{\Psi_{p,q}^{+}}
	=
	\frac{1}{\sqrt{2}}
	\left(
	\ket{p,q}+\ket{q,p}
	\right),
	\quad p<q,
\end{equation}
where $p,q\in\{0,\ldots,M-1\}$ label the spin orbitals.

We therefore introduce the local symmetric
projector for each pair of electron registers
within the orbital subspace:
\begin{equation}
	\begin{aligned}
		\hat{\mathcal{S}}_{ij}
		&=
		\frac{1}{2}
		\sum_{p,q=0}^{M-1}
		\Big(
		\ket{p,q}\bra{p,q}
		+
		\ket{p,q}\bra{q,p}
		\Big)_{ij}.
	\end{aligned}
	\label{eq:symmetric_pair_projector}
\end{equation}
This is the full projector onto the symmetric subspace
of the pair $(i,j)$, expressed as a sum over all ordered pairs
of active spin orbitals.
The factor $1/2$ ensures that $\hat{\mathcal{S}}_{ij}$
is idempotent, $\hat{\mathcal{S}}_{ij}^{2}
=\hat{\mathcal{S}}_{ij}$, and hence an orthogonal projector,
since it is Hermitian.
Accordingly, our permutation penalty is written as
\begin{equation}
	\hat{H}_{\mathrm{perm}}
	=
	2\rho_{\mathrm{perm}}
	\sum_{1\leq i<j\leq N}
	\hat{\mathcal{S}}_{ij}.
	\label{eq:permutation_penalty_projector}
\end{equation}
The factor $2$ compensates for the normalization
of the pair projectors and preserves the original definition
of the permutation penalty.
The range of each pair projector, restricted to its two
electron registers, is the entire symmetric subspace of
the corresponding two-electron tensor-product space.
Specifically, the fermionic antisymmetry constraint necessitates
that the wavefunction vanish for configurations in which two
electrons occupy the same spin orbital, thus leading to the
Pauli exclusion principle.

We also introduce the elementary symmetric projectors
associated with individual pairs of spin orbitals,
\begin{equation}
	\hat{\mathcal{S}}_{ij}^{(p,q)}
	=
\begin{cases}\big(\ket{p,p}\bra{p,p}\big)_{ij},
		& p=q,\\[3pt]
		\big(
		\ket{\Psi_{p,q}^{+}}\bra{\Psi_{p,q}^{+}}
		\big)_{ij},
		& p<q.
	\end{cases}	
\end{equation}
All pair operators are understood to act as the identity
on the remaining electron registers when acting on the full
$N$-electron tensor-product space.
The equivalence with the symmetric transposition projector
follows from
\begin{equation}
	\hat{\mathcal{S}}_{ij}=
	\sum_{0\leq p\leq q<M}
	\hat{\mathcal{S}}_{ij}^{(p,q)}
	=
	\frac{1}{2}
	\left(
	\hat{1}+\hat{P}_{ij}
	\right)
\end{equation}
within the active two-electron Hilbert space,
where $\hat{P}_{ij}$ exchanges the complete spin-orbital states
of electrons $i$ and $j$.
Since the exchange operator satisfies
\begin{equation}
	\hat{P}_{ij}\ket{p,q}
	=
	\ket{q,p},
	\qquad
	\hat{P}_{ij}^{2}=\hat{1},
\end{equation}
the symmetric and antisymmetric pair states are
eigenstates of the exchange operator, with corresponding
eigenvalues $+1$ and $-1$, respectively.
Thus, for $p<q$, the symmetric and antisymmetric pair states
\begin{equation}
	\ket{\Psi_{p,q}^{\pm}}
	=
	\frac{1}{\sqrt{2}}
	\left(
	\ket{p,q}\pm\ket{q,p}
	\right)
\end{equation}
satisfy
\begin{equation}
	\begin{aligned}
		(\hat{1}+\hat{P}_{ij})
		\ket{\Psi_{p,q}^{+}}
		&=
		2\ket{\Psi_{p,q}^{+}},
		&
		\hat{\mathcal{S}}_{ij}^{(p,q)}
		\ket{\Psi_{p,q}^{+}}
		&=
		\ket{\Psi_{p,q}^{+}},
		\\
		(\hat{1}+\hat{P}_{ij})
		\ket{\Psi_{p,q}^{-}}
		&=
		0,
		&
		\hat{\mathcal{S}}_{ij}^{(p,q)}
		\ket{\Psi_{p,q}^{-}}
		&=
		0.
	\end{aligned}
\end{equation}
For $p=q$, the state $\ket{p,p}$ is itself symmetric under
exchange and is therefore assigned unit eigenvalue by the
corresponding diagonal projector.

For $N>2$, the unconstrained tensor-product space
may also contain mixed-symmetry sectors in addition to
the totally symmetric and totally antisymmetric sectors.
The shifted class sum assigns a penalty to each
isotypic sector according to its eigenvalue $c_{[\lambda]}$,
with zero penalty only in the totally antisymmetric sector
$[1^N]$ and a strictly positive penalty in every other sector.
Equivalently, since each symmetric pair projector is positive
semidefinite, a vanishing total permutation penalty requires
the wavefunction to be antisymmetric under every pairwise
exchange. As the transpositions generate $S_N$, this condition
excludes not only the totally symmetric sector but also all
mixed-symmetry contributions.
Consequently, the zero-penalty subspace of
$\hat{H}_{\mathrm{perm}}$ consists of fully antisymmetric
fermionic states.

\subsection{Extra basis size penalty due to the ceiling function ($2^m > M$)}
\label{sec:bin}

The log-encoding, or binary-encoding, assigns $m = \lceil \log_2 M \rceil$ qubits per electron.
Due to the ceiling function, in the case where $M$ is not a power of two, the encoding produces extra $2^{m} - M$ states, $p = M, \dots, 2^m - 1$, and results in the unphysical computational subspace that arises owing to the binary encoding of the register, as illustrated in Fig.~\ref{fig:log_encoding_illustration}. For each electron register $i \in \{1, \dots, N\}$,  we define the local projector onto the orbital basis size as
\begin{equation}
	\hat{\Pi}_{\mathrm{basis}}^{(i)} = \sum_{p=0}^{M-1} \left(|p\rangle\langle p|\right)_i,
\end{equation}
and the complementary projector corresponding to the extra basis subspace will be:
\begin{equation}
	\hat{\mathcal{Q}}^{(i)} = \hat{I}^{(i)} - \hat{\Pi}_{\mathrm{basis}}^{(i)} = \sum_{p=M}^{2^m-1} \left(|p\rangle\langle p|\right)_i,
\end{equation}
where $\hat{I}^{(i)}$ is the identity operator acting on the $m$-qubit register of electron $i$. 
Summing up all $N$ registers gives what we refer to the ceiling
penalty Hamiltonian:
\begin{equation}
	\hat{H}_{\mathrm{ceil}}
	=
	\lambda_{\mathrm{ceil}}
	\sum_{i=1}^{N} \hat{\mathcal{Q}}^{(i)}
	=
	\lambda_{\mathrm{ceil}}
	\sum_{i=1}^{N}\left(\hat{I}^{(i)}-\hat{\Pi}_{\mathrm{basis}}^{(i)}\right),
	\qquad
	\lambda_{\mathrm{ceil}}>0.
\end{equation}
Since each projector $(|p\rangle\langle p|)_i$ is diagonal in the computational basis, the expansion of each single-qubit term by Eq.~\eqref{eq:pauli_diag} leads to the analytical decomposition of $\hat{H}_{\mathrm{ceil}}$ into tensor products of single-qubit operators.

In particular, invalid binary addresses do not reflect a physical property of the $N$-electron wavefunction. Rather, $\hat{H}_{\mathrm{ceil}}$ serves to remove unphysical computational artifacts that result from the tensor-product embedding $\mathcal{H}_N \equiv (\mathbb{C}^{M})^{\otimes N} \subset \mathcal{H}_{\mathrm{reg}, N} \equiv (\mathbb{C}^{2^m})^{\otimes N}$.

\subsection{General Effective Hamiltonian}

Gathering together the relevant constraint terms in the present case of the first quantization ansatz, the generic form of the effective Hamiltonian is described by :
\begin{equation}
\hat{H}_{\mathrm{eff}}=\hat{H}+\hat{H}_{\mathrm{perm}}+\hat{H}_{\mathrm{ceil}},
\end{equation}
where not all constraint terms may necessarily coexist in one realization of the algorithm. In an unconstrained first-quantized algorithm, $\hat{H}_{\mathrm{perm}}$ plays the role of selecting the antisymmetric fermionic Hilbert subspace. 
The ceiling penalty term $\hat{H}_{\mathrm{ceil}}$ only applies to the presence of extra computational labels.
The constraint for particle number does not appear since $N$ is already determined as the number of electron registers in first quantization.

Importantly, these penalty constructions preserve the efficient resource scaling of first-quantized architectures, which requires $Q_{\mathrm{1st}}=N \left\lceil \log_2 M \right\rceil$ qubits. While this penalty approach requires additional operator and measurement costs, they provide a flexible route toward variational first-quantized electronic-structure calculations without requiring the variational ansatz itself to be explicitly restricted to the fermionic sector or to a prescribed spin sector. 
By expressing all constraints through local operators embedded directly into the objective Hamiltonian, this methodology brings first-quantized simulations significantly closer to near-term hardware implementation.

\section{Results and Discussion}
\label{sec:Res_Dis}

\subsection{Antisymmetry Verification}
\label{sec:antisym_verification}
We present the results of the proposed penalty operators on the unconstrained Hamiltonian.
The Hartree--Fock orbitals and associated
electronic integrals $h_{pq}$ and $v_{pqrs}$
in Eq.~(\ref{eq:firstq_H})
were pre-computed using PySCF~\cite{sun2018pyscf,sun2020recent}. All other calculations are conducted using the \texttt{myQLM} package~\cite{haidar2023openmyQLM}.

\begin{figure*}
  \centering
  {\sffamily {\scriptsize (a)}}\includegraphics[width=0.99\columnwidth]{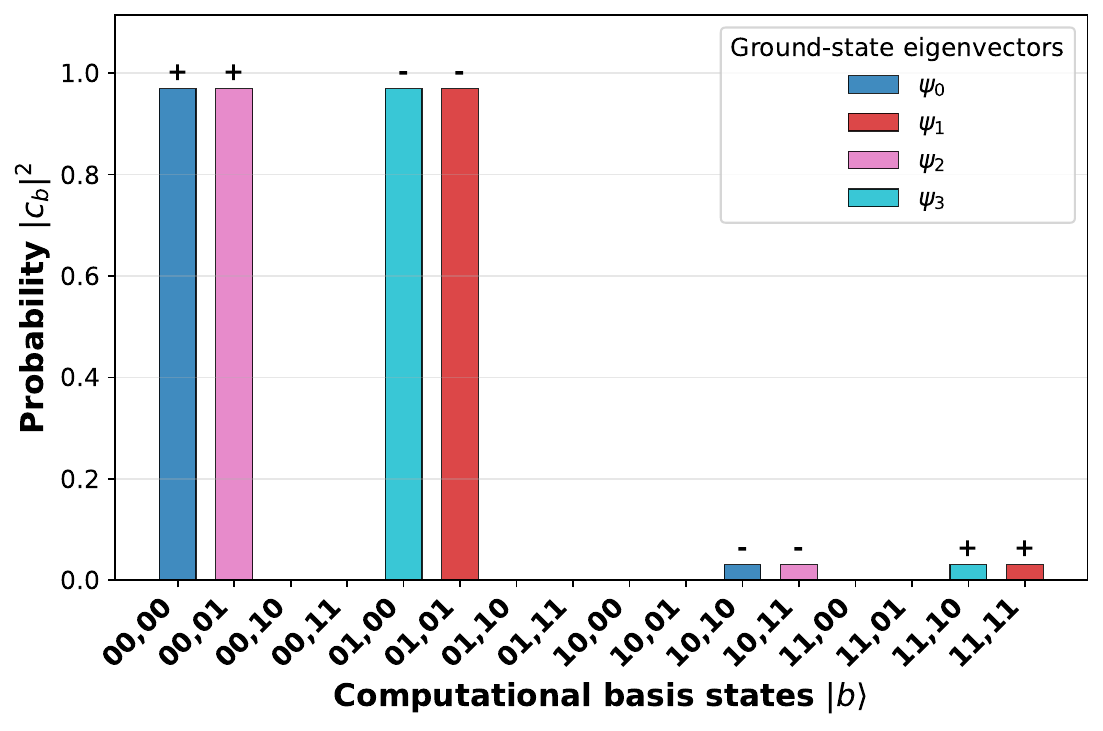}
  {\sffamily {\scriptsize (b)}}\includegraphics[width=0.99\columnwidth]{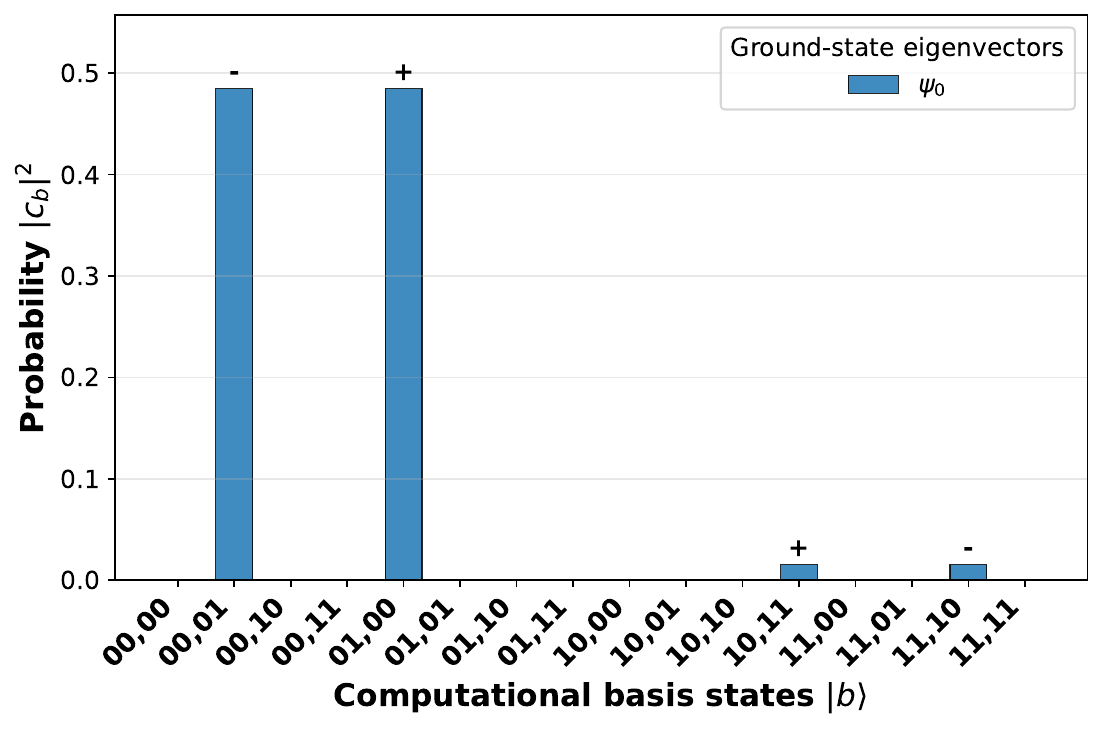} 
  \caption{Computational-basis probability distributions of the ground states of the $\mathrm{H}_2$ molecule at the distance of $1.0\,\text{\AA}$ using the STO-3G basis set and four qubits. (a) Probability distribution of the ground state of $\hat{H}$. (b) Probability distribution of the ground state of $\hat{H}_{\rm eff} = \hat{H} + \hat{H}_{\mathrm{perm}}$.}  
  \label{fig:antisymmetry_verification}
\end{figure*}

Figure~\ref{fig:antisymmetry_verification} illustrates this analysis for the $\mathrm{H}_2$ molecule with a minimal STO-3g basis, at a bond length of $1.0~\text{\AA}$ in a $4$-qubit system, providing a simplified model for discussing the effectiveness of the permutation penalty in enforcing fermionic antisymmetry. 
The encoded Hamiltonians are diagonalized in the complete computational basis, which contains $2^4=16$ states. The bar heights indicate probabilities $P_b=|\langle b|\psi\rangle|^2$, and the signs on the bars correspond to the signs of the respective real amplitudes.

Without penalty, the ground-state space of the unpenalized Hamiltonian $\hat{H}$ is fourfold degenerate, as it is shown in Figure~\ref{fig:antisymmetry_verification}(a). Different colors distinguish the individual eigenvectors $\psi_0,\psi_1,\psi_2,$ and $\psi_3$. The eigenvectors are not individually restricted to the totally antisymmetric subspace. Therefore, non-fermionic states can exist at the same energy level as the ground state.
Indeed, $\ket{\psi_0}$ and $\ket{\psi_3}$ correspond to states where the two electrons share the same quantum numbers, thus violating the Pauli exclusion principle.
$\ket{\psi_1}$ and $\ket{\psi_2}$ are clearly not antisymmetric states and should be combined adequately to form the true antisymmetric ground state in Figure~\ref{fig:antisymmetry_verification}(b).

Figure~\ref{fig:antisymmetry_verification}(b) shows the implementation of \(
\hat{H}_{\rm eff}
= \hat{H} +
\hat{H}_{\mathrm{perm}}\). 
Pairs of computational basis configurations related by exchanging the two electron registers (such as $|00,01\rangle$ and $|01,00\rangle$) exhibit equal probability amplitudes with opposite signs ($+$ and $-$), indicating the antisymmetric behavior of the ground-state wavefunction:
\begin{equation}
	C_{qp}=-C_{pq}.
\end{equation}
This implementation also guarantees the Pauli exclusion principle, as states wherein two electrons reside in the same spin-orbital cannot satisfy the antisymmetry of the wavefunction. Thus, the permutation penalty function allows for a way to enforce the fermionic property of the wavefunction.

\subsection{Exact Spectrum Analysis}
\label{sec:ed_spectrum}
This section continues the analysis of the performance of the proposed penalty operators on the exact spectrum of a multi-electron system, starting with the $\mathrm{H}_2$ molecule (bond length $1.0~\text{\AA}$, 6-31G basis, $N=2$, $M=8$, $6$ qubits) and the $\mathrm{H}_3$ chain (interatomic distance $1.0~\text{\AA}$, STO-3G basis, $N=3$, $M=6$, $9$ qubits). The encoded Hamiltonians are also diagonalized in the complete computational basis, which contains $2^6=64$  and $2^9=512$ states. The Hamiltonian studied here is $\hat{H}_{\rm eff} = \hat H+\hat H_{\mathrm{Perm}}+\hat H_{\mathrm{ceil}}$. 

We analyze the impact of the penalties on the encoded spectrum in order to create an energy gap between the physical and the non-physical states. We implement a sweep test for the invariance of the fermionic levels, the monotonic rise of all other levels, and the existence of a threshold strength $\rho_t$ above which the lowest eigenstates are the fermionic ground manifold.

\begin{figure*}
    \centering
    \includegraphics[width=1.0\textwidth]{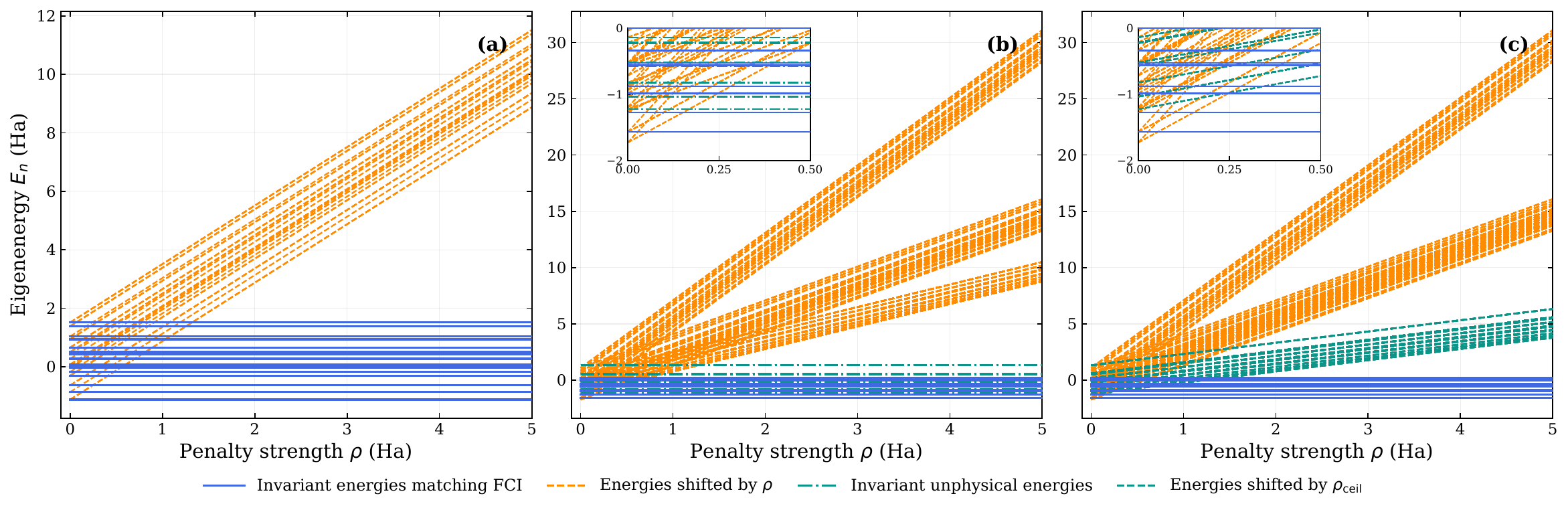}
    \caption{Exact evolution of the energy spectrum of $\hat{H}_{\rm eff} = \hat{H} + \hat{H}_{\rm perm} + \hat{H}_{\rm ceil}$ as a function of the penalty strength. 
    (a) H$_2$ in the 6-31G basis (6 qubits), with increasing $\rho_{\rm perm}$ while keeping $\rho_{\rm ceil} = 0$. 
    (b) H$_3$ in the STO-3G basis (9 qubits), with increasing $\rho_{\rm perm}$ while keeping $\rho_{\rm ceil} = 0$. 
    (c) H$_3$ with the combined penalty sweep, $\rho_{\mathrm{perm}}=\rho_{\mathrm{ceil}}=\rho$.} 
\label{fig:three_penalty_sweeps}
\end{figure*}

Figure~\ref{fig:three_penalty_sweeps} shows the exact evolution of the spectrum as a function of penalty strength $\rho$. At $\rho=0$, the spectrum contains all possible eigenstates of the unconstrained Hilbert space, including non-physical ones. Increasing $\rho$ lifts the unwanted eigenstates outside of the desired antisymmetric sector, enabling the physical spectrum to separate from non-physical low-lying eigenstates.

Figure~\ref{fig:three_penalty_sweeps}(a) shows the permutation penalty sweep of the H$_2$ molecule in the 6-31G basis. Out of the 64 total computational-basis states, 28 remain invariant under increasing $\rho_{\text{perm}}$, shown as solid blue lines, representing the antisymmetric subspace dimension $\binom{8}{2}=28$. 
These states reproduce the physical FCI spectrum. The remaining 36 branches (dashed orange lines) have positive energy shifts as $\rho_{\text{perm}}$ increases, representing non-physical states outside of the antisymmetric sector.
In this case, where $M$ is a power of two, there is no unused labels
and the ground state of $\hat{H}_{\rm eff}$
becomes the physical antisymmetric fermionic ground state as soon as $\rho_{\rm perm} > 0$.

Figure~\ref{fig:three_penalty_sweeps}(b) demonstrates the corresponding permutation penalty sweep of the H$_3$ molecule in the STO-3G basis. From the total 512 energy branches, 190 are invariant under $\rho_{\text{perm}}$. 
Among them, 20 agree with the energy spectrum of FCI
as expected from the dimension of the antisymmetric subspace constructed from the six physical spin orbitals of H$_3$, $\binom{6}{3}=20$. 
The other 170 states do not correspond to physical FCI eigenstates. 
In particular, the three-electron registers contain eight computational basis states each, although only six represent physical spin orbitals. 
The antisymmetric subspace of the full eight-state register space has dimension $\binom{8}{3}=56$, of which 36 states involve at least one unused label. 
These additional states illustrate that the application of the permutation penalty alone does not successfully discriminate between the physical and non-physical spectrum of H$_3$. 
There remains some extra states that
are antisymmetric (because not impacted by $\rho_{\rm perm}$)
but represent unphysical states
that are contaminated by the extra computational basis states coming from the ceiling function, as discussed in Sec.~\ref{sec:bin}.
For H$_3$, these many-body states have a higher energy than the physical ground-state energy,
but they will be problematic if excited states are targeted.
This inadequacy calls for an additional penalty term to penalize the extra computational basis states.

In Fig.~\ref{fig:three_penalty_sweeps}(c), we add $\rho_{\rm ceil}$ such that $\rho_{\mathrm{perm}} = \rho_{\mathrm{ceil}} = \rho$. 
As expected, we notice that the introduction of the ceiling penalty eliminates the invariance of the unphysical states
with respect to the penalty strength,
such that only the 20 states that coincide with the physical FCI spectrum remain invariant. 
The remaining 492 states acquire an energy that is dependent on the penalty strength. 
In this case, both the permutation and ceiling penalty operators 
commute with each other, as well as the molecular Hamiltonian. 
Hence, their contribution to the energy adds up to give the final energy spectrum. 
Interestingly, due to the presence of permutation symmetries in the first-quantized electronic Hamiltonian, $[\hat H,\hat P_\pi]=0$, the Hamiltonian becomes block-diagonal within each permutation sector, and the pairwise penalty acts as a scalar $\varepsilon_\lambda$ in each sector (see Appendix~\ref{app:penalty_action}). 
It vanishes for the fermionic sector $\lambda = (1,1,1)$ (blue lines), 
while the mixed sector $\lambda = (2,1)$ and symmetric sector $\lambda = (3)$ (orange dashed lines) are shifted by $3\rho$ and $6\rho$, respectively.

As readily seen in the inset of Fig.~\ref{fig:three_penalty_sweeps},
the first 20 low-lying states
of $\hat{H}_{\rm eff}$
are not the physical antisymmetric states
until $\rho$ is sufficiently large.
As our study focuses on the variational preparation of the ground state,
we focus on the inset of panels (b) and (c) and propose a penalty strength of $\rho = 0.5$ Hartree
that sufficiently separates the fermionic ground state from non-physical states.

\subsection{Convergence of the Variational Quantum Eigensolver}
\label{sec:hea_vqe}

Variational algorithms, in general, are used to prepare the ground state of a system ~\cite{peruzzo2014variational}, and their efficiency depends on the ansatz used. 
Standard VQE is broadly divided into two main categories: physically-motivated ansatze ~\cite{yung2014transistor, barkoutsos2018quantum, romero2019strategies, lee2018generalized, evangelista2019exact, sokolov2020quantum, smart2021quantum, marecat2023recursive, materia2024quantum, greene2021generalized} and hardware-efficient ansatze ~\cite{kandala2017hardware,o2019generalized, grimsley2019trotterized, motta2021low}. 
The former, associated with deep circuits, is highly complex to implement on current NISQ devices but usually preserves some of the system's symmetries, while the latter uses shallow circuits and can be implemented directly on the quantum device. 
In this work, we employ the standard HEA-VQE algorithm implemented within the \texttt{myQLM} software package.

 Within this framework, the operator-level penalties introduced in the previous section lift every non-fermionic permutation-symmetry sector of the first-quantized Hilbert space above the fermionic sector $\mathcal{H}^{[1^N]}$ and thereby serve as energetic constraints that isolate the physical states. 
 $E_\Psi=\langle\Psi|\hat H_{\rm eff}|\Psi\rangle$ denotes the expectation value of the effective Hamiltonian with respect to
 the prepared wavefunction $\ket{\Psi}$, while $\Delta E=E_\Psi-E_{\mathrm{FCI}}$ is the error plotted on the graphs. 
 The fidelity $F=|\langle\Psi_0|\Psi\rangle|^2$ is taken with respect to the exact ground-state 
 $|\Psi_0\rangle$ of the effective Hamiltonian; hence, $(1-F)$ represents the sector of the wavefunction outside the ground state manifold. 
 The sector decomposition, the sector weights $p_\lambda$, and all diagnostic quantities used below are defined in Appendix~\ref{app:sectors}. We aim to check whether the effective Hamiltonian can be efficiently optimized using standard qubit-based quantum circuit simulation.

\subsubsection{$\mathrm{H}_2$ in the 6-31G basis}
First, we benchmarked the HEA-VQE algorithm for the $H_2$ molecule in the 6-31G basis set. 
This problem involved 8 spin-orbitals, resulting in 6 qubits encoding the molecule. Our choice of a hardware-efficient ansatz consisted of 5 layers comprising a cascade of $R_Y$ single-qubit rotations and the entanglement layer of CNOT gates, arranged in the linear connectivity of qubits of the HEA (see Fig.~\ref{fig:ivqe_cir} in the appendices). 
The optimization procedure used a gradient-based method (L-BFGS-B), and a permutation penalty parameter set to $\rho_{\mathrm{perm}}=0.5$. 

\begin{figure}
    \centering
    \includegraphics[width=1.0\linewidth]
    {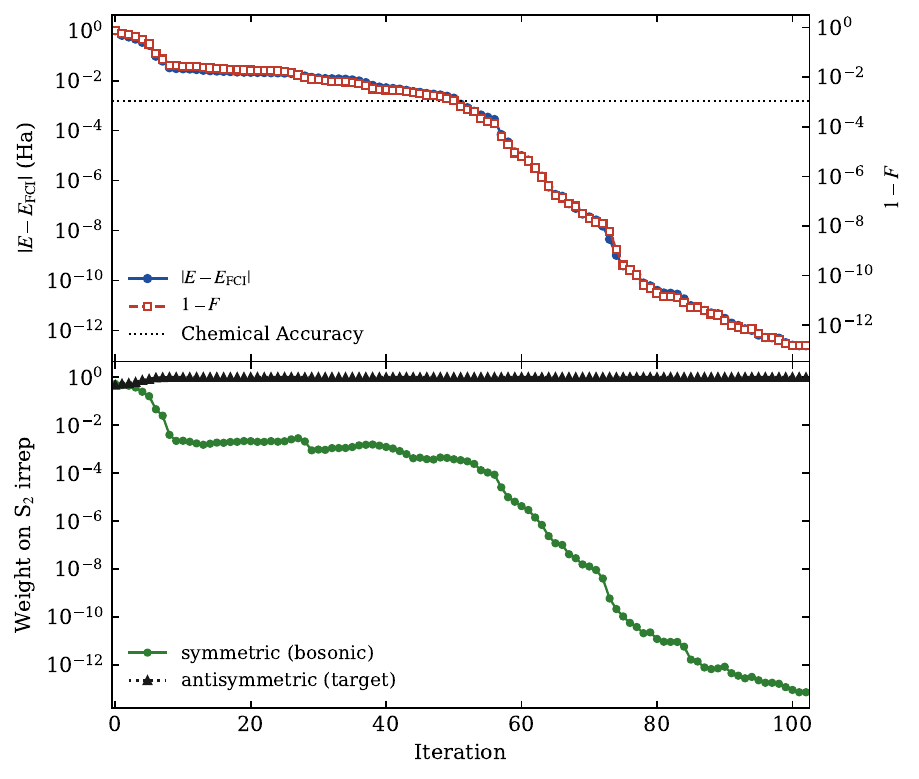}
    \caption{
    Convergence of standard HEA-VQE for $\mathrm{H}_2$ in the 6-31G basis (6 qubits, five layers, $\rho_{\mathrm{perm}}=0.5$~Ha).
    Top: energy error relative to the FCI reference, $|E-E_{\mathrm{FCI}}|$ (left axis, dotted line: chemical accuracy, $1.6$~mHa), and infidelity $1-F$ (right axis); both decrease below $10^{-12}$.
    Bottom: weights of the optimized state on the symmetric and antisymmetric irreps of $S_2$.
    }
    \label{fig:HEA_VQE_convergence}
\end{figure}

Both the energy error $|E-E_{\rm FCI}|$ and the infidelity $1-F$ converge simultaneously to below the tolerance limit of $10^{-12}$, with the final value of the energy error close to $10^{-13}$ at the convergence point (see Fig.~\ref{fig:HEA_VQE_convergence}). The convergence of energy errors to below the $1.6$ mHa chemical accuracy level occurs around iteration 51, ensuring accurate convergence of both metrics to reach the exact eigenstate reference. 

Furthermore, the sector weights show that the prepared state is
indeed antisymmetric: for $N=2$, only the symmetric and antisymmetric sectors exist, and the symmetric weight decreases to below $10^{-12}$. 
The antisymmetric sector weight $p_{(1^{2})}\approx 1$ is observed (lower panel of Fig.~\ref{fig:HEA_VQE_convergence}), indicating that the optimized state is fully antisymmetric.


In general, the H$_2$ result demonstrates a successful benchmark of the suggested Hamiltonian mapping and the variational approach based on qubits. However, this convergence does not prove that standard HEA-VQE will remain efficient as the circuit grows.
This is known and expected from studies on barren plateaus, for instance in Ref. ~\cite{uvarov2021barren,larocca2025barren}, and it is known that penalization actually makes the parameter landscape even more complicated. 
To assess the scalability of the variational approach beyond the $\mathrm{H}_2$ benchmark, we investigate the convergence of HEA-VQE for the $\mathrm{H}_3$ system in the STO-3G basis set, resulting in a 9-qubit system and setting $\rho_{\mathrm{perm}}=0.5$~Ha.

\subsubsection{$\mathrm{H}_3$ in the STO-3G basis}

\begin{figure}
    \centering
    \includegraphics[width=1.0\linewidth]
        {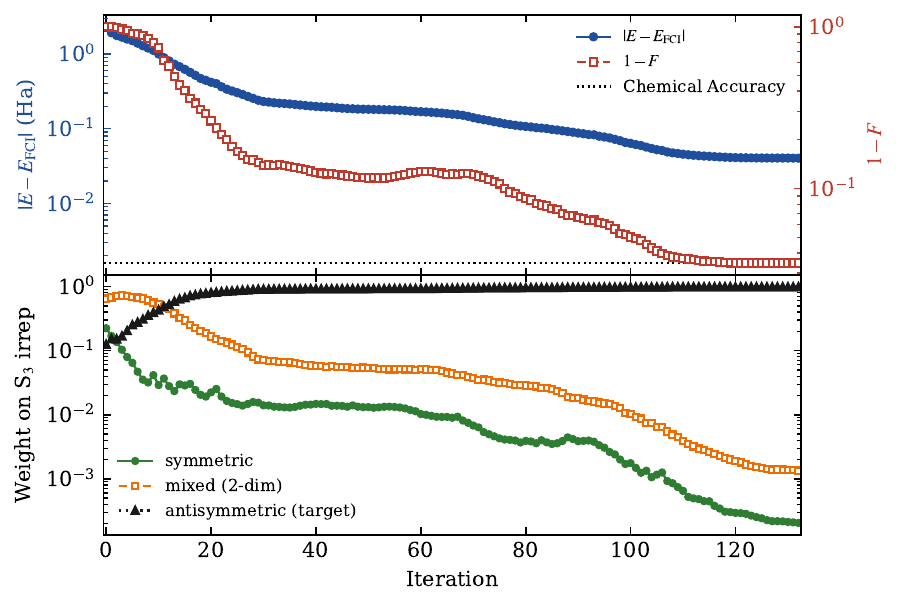}
    \caption{HEA-VQE convergence for $\mathrm{H}_3$ in the STO-3G basis (9 qubits, $N_L=11$ layers, $\rho_{\mathrm{perm}}=0.5$~Ha).
    Top: energy error $|E-E_{\mathrm{FCI}}|$ (left axis, dotted line: chemical accuracy, $1.6$~mHa) and infidelity $1-F$ (right axis).
    Bottom: weights of the optimized state on the symmetric $(3)$, mixed $(2,1)$ and antisymmetric $(1^3)$ irreps of $S_3$.}
    \label{fig:h3_vqe_convergence}
\end{figure}

In contrast to the convergence observed for \(\mathrm{H}_2\), the optimization shown in Fig.~\ref{fig:h3_vqe_convergence} exhibits a prolonged stagnation over the optimization interval with the L-BFGS-B optimizer. We use deeper ansatzes than $\mathrm{H}_2$, as shown in Table~\ref{tab:hea_h3}, using $N_L=9, 10, 11, 12, 13, 14$ layers for the search for convergence. 
$N_L = 12$ layers give the lowest error values, and no significant improvement is observed when adding more layers.  
Fig.~\ref{fig:h3_vqe_convergence} shows the convergence for $L=12$, and after $132$ iterations, the energy error is $40$~mHa, far from chemical accuracy, and the infidelity is $3.46\times10^{-2}$. The optimized state is thus far from the FCI reference state.

\begin{table}[htbp]
\centering
\caption{Final results of HEA-VQE for $\mathrm{H}_3$ (STO-3G, 9 qubits, $\rho_{\mathrm{perm}}=0.5$~Ha) for $N_L$ layers: number of iterations, Energy error ($E-E_{\mathrm{FCI}}$), infidelity, and the weights on the symmetric $(3)$, antisymmetric $(1^3)$, and mixed $(2,1)$ sectors.}
\label{tab:hea_h3}
\begin{tabular}{c|c|c|c|c|c|c}
$N_L$ & iter& $E_{\text{error}}$ (mHa) & $1-F$ & $p_{(3)}$ & $p_{(1^3)}$ & $p_{(2,1)}$\\ \hline
9 & 108 & $155$ & $0.2593$ & $2.5\times10^{-3}$ & $0.9768$ & $2.0\times10^{-2}$\\
10 & 127 & $112$ & $0.0676$ & $9.8\times10^{-3}$ & $0.9626$ & $2.7\times10^{-2}$\\
11 & 75 & $42$ & $0.0372$ & $2.0\times10^{-4}$ & $0.999$ & $7.0\times10^{-4}$\\
12 & 132 & $40$ & $0.0346$ & $2.0\times10^{-4}$ & $0.9985$ & $1.3\times10^{-3}$\\
13 & 121 & $42$ & $0.0363$ & $3.0\times10^{-4}$ & $0.9986$ & $1.1\times10^{-3}$\\
14 & 108 & $95$ & $0.0669$ & $4.2\times10^{-3}$ & $0.9699$ & $2.6\times10^{-2}$
\end{tabular}
\end{table}

Sector decomposition analysis shows that the optimized state gives $p_{(1^3)}=0.9985$, and that the non-antisymmetric contribution of $1.5\times10^{-3}$ is much smaller than the corresponding infidelity $1-F\simeq3\times10^{-2}$.
Hence, although it seems that we have almost reached the fully antisymmetric state,
the impact on the fidelity of the state remains significant. 
This highlights the limitation of relying on the conventional HEA-VQE algorithm,
where the ansatz can have a good expressivity but a weak trainability, with barren-plateau-like behavior where gradients of the variational cost function can become exponentially suppressed, making parameter optimization increasingly difficult as system size grows~\cite{akande2025variational,holmes2022connecting,uvarov2021barren,larocca2025barren,hashimoto2026comprehensive}. 
However, the convergence curves alone do not conclude on the presence of a barren plateau; additional diagnostics, such as the variance of cost-function gradients, would be required to confirm it. 
Regardless of its precise origin, this optimization issue shows that the chosen HEA-VQE algorithm does not reliably recover the target state for this example, under the optimization settings considered here. 
This motivates the use of the iterative VQE (IVQE) strategy~\cite{akande2025variational}. 
Rather than relying exclusively on the optimization of a single parameterized ansatz, the IVQE strategy constructs the variational subspace iteratively, incorporating additional states to improve the representation of the target eigenstate.

\subsection{Convergence of the Iterative Variational Quantum Eigensolver}
\label{sec:ivqe}

To analyze larger molecular systems within the scope of HEA in variational quantum algorithms, we use IVQE formally developed in Ref.~\cite{akande2025variational}. 
This approach sequentially constructs a low-energy variational subspace,
in the spirit of quantum subspace methods~\cite{motta2024subspace}, guided by a symmetry-aware cost function. This iterative scheme used here simply offers a trade-off between circuit depth and the number of iterations to avoid optimization issues.

In this subspace construction, the target ground-state vector $|\Psi_0 (\bmtheta)\rangle$ is decomposed into linear combination of a starting reference state $|\phi_0 \rangle$ and a complementary variational reflecting state, $U(\bmtheta)|\phi_1\rangle$, developed through a generalized Householder transformation~\cite{householder}:
\begin{equation}\label{eq:IVQE_state}
    |\Psi_0(\bmtheta)\rangle = \omega|\Phi_0\rangle + \sqrt{1-\omega^2}U(\bmtheta)|\Phi_1\rangle .
\end{equation}
To apply this approach to the first-quantization formalism, the starting reference state $|\Phi_0\rangle$ is chosen to be a Hartree product state. For example, $|\Phi_0\rangle = |000_{e1}, 001_{e2}, 010_{e3}\rangle$ for a $N=3$ case, since the three qubit registers used are uniquely labeled, any permutation of $|\Phi_0\rangle$ is orthogonal to it; the weights of its sectors (see Appendix~\ref{app:sectors}) are thus $(p_{(3)},p_{(2,1)},p_{(1^3)})=(\tfrac16,\tfrac23,\tfrac16)$ -- only one out of six starting state is antisymmetric, and hence the other five are removed by penalized optimization.

The parameters $\bmtheta$
of $|\Phi_1(\bmtheta)\rangle$ are the same as traditional HEA-VQE (see Appendix~\ref{app:ivqe_cir}),
but the cost function is not anymore the ground-state energy but
the gain energy $E_G(\theta)$
defined in the subspace
spanned by $\lbrace \ket{\Phi_0}, \ket{\Phi_1(\bmtheta)}\rbrace$ as
\begin{equation}
    E_G(\bmtheta) = \frac{\Delta(\bmtheta)}{2} \left[ 1 - \sqrt{1 + \frac{4\widetilde{H}_{01}(\bmtheta)\widetilde{H}_{10}(\bmtheta)}{\Delta(\bmtheta)^2}} \right],
\label{eq:Egain}
\end{equation}
where $\Delta(\bmtheta) = \widetilde{H}_{11}(\bmtheta) - H_{00}$, while the matrix elements of the Hamiltonian in the subspace of states are defined as $H_{00} = \langle \Phi_0| \hat{H}_{\text{eff}}| \Phi_0\rangle$, $\widetilde{H}_{01}(\bmtheta) = \langle \Phi_0| \hat{H}_{\text{eff}}|U(\bmtheta)\Phi_1\rangle$, $\widetilde{H}_{10}(\bmtheta) = \langle \Phi_1 U^\dagger(\bmtheta)| \hat{H}_{\text{eff}}| \Phi_0\rangle$, and $\widetilde{H}_{11}(\bmtheta) = \langle \Phi_1 U^\dagger(\bmtheta)| \hat{H}_{\text{eff}}| U(\bmtheta) \Phi_1 \rangle$. The cost function given in Eq.~\eqref{eq:Egain} applies only when $\Delta(\bmtheta)>0$; in general, $E_G$ is the minimum eigenvalue of the matrix minus $H_{00}$. 
The resulting ground-state energy within this subspace is then computed as
\begin{equation}
  \label{eq:E0}
    E_0(\bmtheta^*) = H_{00} + E_G(\bmtheta^*),
\end{equation}
where $\bmtheta^*$ denote the converged parameters.
The lowest eigenvector of the $2\times2$ Hamiltonian $\widetilde{H}(\bmtheta^*)$
becomes the new reference $|\Phi_0\rangle \equiv \ket{\Psi_0(\bmtheta^*)}$
for the next iteration of IVQE, and a new reflecting state $|\Phi_1(\bmtheta)\rangle$ is optimized to construct a new $2\times 2$ subspace
spanned by $\lbrace \ket{\Psi_0(\bmtheta^{*(s)})},\ket{\Phi_1(\bmtheta^{*(s+1)})} \rbrace$ at iteration $s+1$.
As the constraints are built in terms of operators ($\hat{H}_{\text{perm}}$ and $\hat{H}_{\text{ceil}}$), the IVQE procedure can be carried out in the first quantization without the need of preparing the antisymmetric state on the quantum hardware.

\subsubsection{$\mathrm{H}_3$ in the STO-3G basis}

\begin{figure}
  {\sffamily {\scriptsize (a)}}\includegraphics[width=0.99\columnwidth]{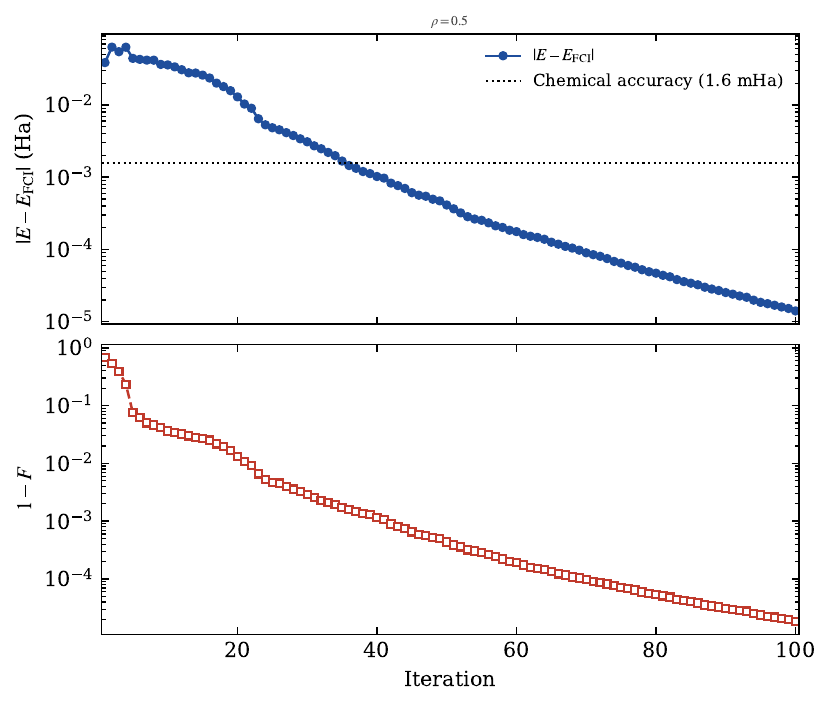}\\
  {\sffamily {\scriptsize (b)}}\includegraphics[width=0.99\columnwidth]{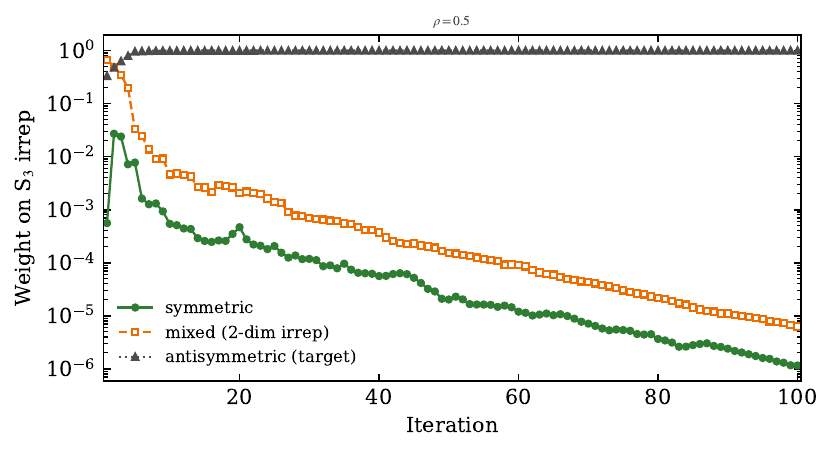}
  \caption{Iterative VQE for $\mathrm{H}_3$ (9 qubits, $N_L=1$), starting from a Hartree product state. (a) Energy error $|\Delta E|$ (top, dotted line: chemical accuracy, 1.6~mHa) and infidelity $1-F$ to the exact ground manifold (bottom) versus iteration; shaded bands mark the penalty strength $\rho$. (b) Weights of the optimized state on the symmetric $(3)$ and mixed $(2,1)$ sectors; the weight on the fermionic sector $(1^3)$ is the complement.}
  \label{fig:ivqe_h3}
\end{figure}

The energy error and infidelity for the $\mathrm{H}_3$ system on $9$ qubits using a one-layer ($N_L=1$) hardware-efficient ansatz starting from the Hartree product state of $1/6$ fermionic sector weight are shown in Figure~\ref{fig:ivqe_h3}. The optimizer lowers the energy with moving the state into the fermionic sector. With the penalty $\rho=0.5$, we observe that both $\Delta E$ and $1-F$ decrease simultaneously; $\Delta E$ becomes less than chemical accuracy by iteration 35 ($1.4588$~mHa) and achieves $0.0161$~mHa by iteration 100 when $1-F=2.19\times10^{-5}$, i.e., the non-fermionic weight is less than $10^{-12}$. This confirms that the optimizer converges to the antisymmetric subspace as the weight transfers away from the symmetric and mixed subspaces.

\subsubsection{$\mathrm{H}_4$ in the STO-3G basis}

\begin{figure}
  {\sffamily {\scriptsize (a)}}\includegraphics[width=0.99\columnwidth]{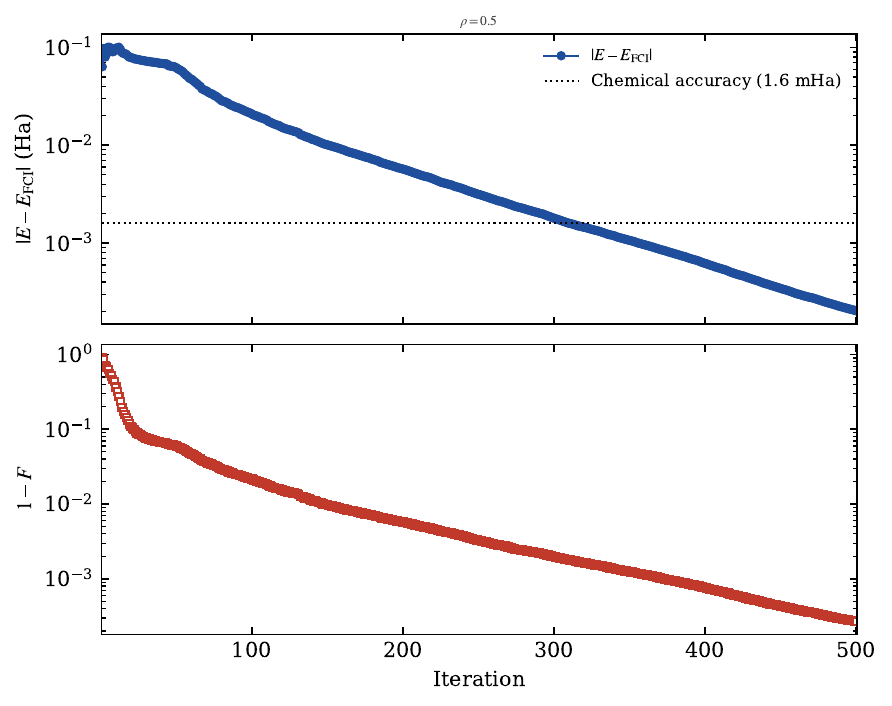}\\
  {\sffamily {\scriptsize (b)}}\includegraphics[width=0.99\columnwidth]{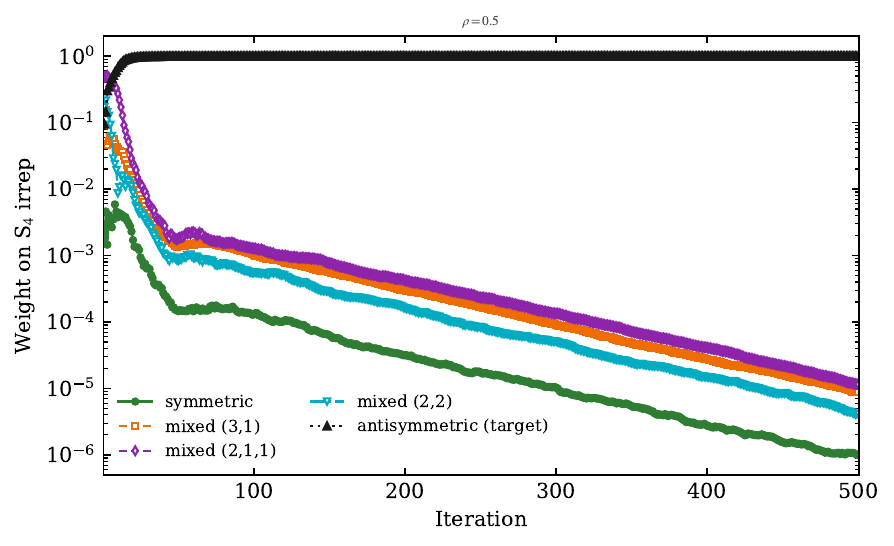}
  \caption{Iterative VQE for $\mathrm{H}_4$ (12 qubits, $N_L = 2$), starting from a Hartree product state. (a) Energy error $|\Delta E|$ (top, dotted line: chemical accuracy, 1.6~mHa) and infidelity $1-F$ to the exact ground manifold (bottom) versus iteration; shaded bands mark the penalty strength $\rho$. (b) Weights of the optimized state on the symmetric $(4)$, mixed $(3,1)$, mixed $(2,1,1)$ and mixed $(2,2)$ sectors; the weight on the fermionic sector $(1^4)$ is the complement.}
  \label{fig:ivqe_h4}
\end{figure}

The same approach was used for $\mathrm{H}_4$, a 12-qubit Hamiltonian with $N=4$ electrons. Increasing the number of electrons from $N=3$ to $N=4$ more than doubled the unphysical space, with five permutation sectors emerging ($d_\lambda=1,3,2,3,1$ dimensions). The penalty raised each sector by $12\rho$, $8\rho$, $6\rho$, $4\rho$, and $0$, 
respectively (see Appendix~\ref{app:penalty_action}), placing the lowest unphysical sector $(2,1,1)$ $4\rho$ above the fermionic one. 
Increased unphysical states made optimization harder, especially if the penalty terms are not properly regularized. The convergence and infidelity trajectories are shown in Fig.~\ref{fig:ivqe_h4}. 
Starting with $N_L=2$ layers and a fermionic sector weight of $1/24$, chemical accuracy was achieved after 311 iterations, and the energy continued to decrease at $500$ 
iterations, with an infidelity of $2.7\times10^{-4}$ and a fermionic weight of $0.99999$. 
Despite a massive increase in Hilbert space dimension and variational complexity, IVQE suppressed unphysical sectors, 
and the optimization converges exponentially fast to the antisymmetric ground state
with respect to the number of IVQE iterations.

Such results provide a significant physical implication: even in cases where the initial state is a completely distinguishable Hartree-product ($1/N!\cdot d_{(1^N)}^2=1/N!$ of the weight is fermionic), the variational optimization drives the resulting state into the fermionic sector, having a non-fermionic weight of less than $10^{-5}$. 
Consequently, the sector weight provides the proper physically relevant criterion of convergence, confirming the validity of our approach to the imposition of fermionic constraints via operator-level in the first-quantized formalism.

\section{Conclusions}
\label{sec:conclusions}

In this work, we have proposed and investigated an alternative to constructing antisymmetric circuits in the first-quantized electronic-structure formalism by imposing fermionic constraints at the operator level.
The penalty operators are added to the unconstrained electronic Hamiltonian, encoded in $N\lceil\log_2 M\rceil$ qubits. 
Because the Hamiltonian commutes with the permutations of the electron registers, the space spanned by the Hamiltonian is decomposed into symmetry sectors characterized by the irreps of $S_N$, 
and the penalty operators lift all the non-fermionic symmetry sectors above the fermionic symmetry sector. 
Above a penalty strength threshold  $\rho_t$, the ground manifold of the effective Hamiltonian is the fermionic one.

We have shown via exact diagonalization of the effective Hamiltonian (Sec.~\ref{sec:ed_spectrum}) that in $\mathrm{H}_3$, fermionic state energies remain invariant with respect to the applied penalties, 
matching FCI energies. 
Other unphysical energy levels increase with the penalty strength,
clearly separating the physical sector from the non-physical one.
While the penalty terms are sufficient for imposing fermionic constraints within exact diagonalization,
a conventional HEA-VQE algorithm can fail to achieve a good fidelity when the system size increases,
which is a known trainability issue of the HEA.
We successfully bypass this convergence issue by using
the IVQE algorithm,
in the spirit of the quantum subspace methods.
These results are based on exact statevector simulations of small systems ($\mathrm{H}_2$, $\mathrm{H}_3$, and $\mathrm{H}_4$ molecular chains) with empirically chosen penalty strengths and no shot or hardware noise.
On hardware, each iteration requires estimating the two-level problem's matrix elements with a finite number of shots. Investigating the dependence of iteration count and measurement costs on system size, the choice of the penalty strengths, and shot and hardware noise would be a worthwhile next step.

\section*{Acknowledgments}

We thank the French National Research Agency (ANR) under the project ANR-23-CE29-0004-01 and ANR-23-PETQ-0006. We acknowledge support from the Institute for Quantum Technologies in Occitanie for its support through the PhD funding program AMI CMA QuantEDU-France (project ‘Quddles’). 

\section*{Data availability}

All the data and python scripts to generate the figures of this manuscript are available on Zenodo~\cite{akande_Zenodo}.

\newcommand{\Aa}[0]{Aa}

\appendix
\section{Permutation-symmetry sectors and sector weights}
\label{app:sectors}
The appendix contains definitions of the symmetry notations used in Sec.~\ref{sec:ivqe}. The penalty parameters are denoted by $\rho$, and the partitions (irreps) of $S_N$ by $\lambda$. Sector decomposition of the Hilbert space and dimension formulas can be found in Sec.~\ref{sec:perm_sectors}, while here we will just list the operational definitions. See standard references as Refs.~\cite{bastidas2025unification,JamesKerber1981,Sagan2001,Hamermesh1962,Coleman1968,Pauncz1995}.

\subsection{Setting and Permutation Operators}

Consider the single register space $\mathcal H_1=\mathbb C^{M}$ ($M=8$: two orbital qubits and one spin qubit) and the $N$-register space $\mathcal H_N=\mathcal H_1^{\otimes N}$ ($N=3$: $9$ qubits, $\dim\mathcal H_N=M^N=512$; $N=4$: $12$ qubits, $\dim\mathcal H_N=4096$).The normalized state vector resulting from the quantum circuit is $|\Psi\rangle\in\mathcal H_N$. For $\pi\in S_N$, the unitary $\hat P_\pi$ re-labels the registers:

\begin{equation}
  \hat P_\pi\,|x_1,\dots,x_N\rangle
  =|x_{\pi^{-1}(1)},\dots,x_{\pi^{-1}(N)}\rangle .
\end{equation}

This corresponds to a complete swap of the full 3-qubit register blocks. One can see that $\hat P_\pi\hat P_{\pi'}=\hat P_{\pi\pi'}$ and
$\hat P^\dagger_\pi=\hat P_{\pi^{-1}}$. For $N=3$, $S_3$ contains six elements belonging to three conjugacy classes: the identity $e$, the three transpositions $T=\{(12),(13),(23)\}$, and the two cyclic permutations $C=\{(123),(132)\}$.

\subsection{Irreps, Characters, and Sector Projectors}
The irreps of $S_N$ are characterized by partitions $\lambda\vdash N$; for $N=3$ these are $(3)$, $(2,1)$, and $(1^3)$. The dimension $d_\lambda$ can be calculated using the hook-length formula $d_\lambda=N!/\prod_{\text{boxes}}h$; hence $d_{(3)}=1$, $d_{(2,1)}=2$, $d_{(1^3)}=1$ ($\sum_\lambda d_\lambda^2=3!$). The character $\chi^{[\lambda]}(\pi)=\operatorname{Tr}\, D^{[\lambda]}(\pi)$ is the trace of $\pi$ in the irrep and is a function of the class of $\pi$ only:
\begin{center}
\begin{tabular}{c|ccc}
 & $e$ & $T$ (3 elements) & $C$ (2 elements)\\ \hline
$\chi^{[(3)]}$   & $1$ & $\phantom{-}1$ & $\phantom{-}1$\\
$\chi^{[(2,1)]}$ & $2$ & $\phantom{-}0$ & $-1$\\
$\chi^{[(1^3)]}$ & $1$ & $-1$ & $\phantom{-}1$
\end{tabular}
\end{center}

In this case $(3)$ corresponds to the trivial representation ($\chi=1$), $(1^3)$ corresponds to the sign representation ($\chi=\operatorname{sgn}\pi$),
and $(2,1)$ corresponds to the three-dimensional permutation representation with the character equal to the number of fixed points of $\pi$ ($3,1,0$), after subtracting the trivial one.

The projector onto the isotypic sector $\mathcal H^{[\lambda]}$, containing all copies of the irrep $\lambda$, is given by

\begin{equation}
  \hat\Pi^{[\lambda]}=\frac{d_\lambda}{N!}\sum_{\pi\in S_N}
  \chi^{[\lambda]}(\pi)\,\hat P_\pi.
  \label{eq:app_projector}
\end{equation}

This is a set of Hermitian operators ($\chi$ is real and each class is closed under the inversion operation), mutually orthogonal and complete, $\sum_\lambda\hat\Pi^{[\lambda]}=\hat{1}$, and commuting with $\hat H$, as $\hat H$ commutes with all $\hat P_\pi$. This means that the Hamiltonian is block-diagonal in these sectors. For the case $N=3$ and $M=8$, the isotypic sector dimensions are $\dim\mathcal H^{[(3)]}=\binom{M+2}{3}=120$, $\dim\mathcal H^{[(1^3)]}=\binom{M}{3}=56$, and $\dim\mathcal H^{[(2,1)]}=2\cdot168=336$ summing up to $512$. Excluding the forbidden orbital index, the physical fermionic space has dimension $\binom{6}{3}=20$.

\subsection{Sector Weights of a Variational State}
The weight of $|\Psi\rangle$ in sector $\lambda$ is the probability of finding the state there and is given by
\begin{equation}
	p_\lambda=\langle\Psi|\hat\Pi^{[\lambda]}|\Psi\rangle
	=\frac{d_\lambda}{N!}\sum_{\pi}\chi^{[\lambda]}(\pi)\,
	\langle\Psi|\hat P_\pi|\Psi\rangle ,
	\label{eq:app_weight}
\end{equation}
with $p_\lambda\ge0$ and $\sum_\lambda p_\lambda=1$. 
The only required quantities are the overlaps of $|\Psi\rangle$ with its register permutations. Let us define such sums for $N=3$
\begin{align}
	t&=\sum_{\pi\in T}\operatorname{Re}\langle\Psi|\hat P_\pi|\Psi\rangle ,\\
	c&=\sum_{\pi\in C}\operatorname{Re}\langle\Psi|\hat P_\pi|\Psi\rangle ,
\end{align}

These are real since transpositions are Hermitian and the two cyclic permutations are inverses of each other. Upon substitution of the character table,

\begin{align}
	p_{(3)}&=\tfrac16\,(1+t+c),\\
	p_{(1^3)}&=\tfrac16\,(1-t+c),\\
	p_{(2,1)}&=\tfrac13\,(2-c).
	\label{eq:app_pexplicit}
\end{align}

We see that $p_{(3)}$, $p_{(1^3)}$, and $p_{(2,1)}$ are the bosonic, fermionic, and mixed sector weights, respectively, and that $p_{(1^3)} = 1$ only if $|\Psi\rangle$ is totally antisymmetric. Numerically, $t$ and $c$ are computed by permuting the registers and computing five overlaps.

\paragraph{Illustrative examples.}
For $N=2$ and two one-particle labels $a\neq b$, the product state $|ab\rangle$ is mapped to the orthogonal state $|ba\rangle$ by $\hat P_{12}$, so
$\langle\hat P_{12}\rangle=0$ and $p_{\mathrm{sym}}=p_{\mathrm{anti}}=1/2$: a Hartree product is half bosonic and half fermionic, and only  $(|ab\rangle-|ba\rangle)/\sqrt2$ is the fermionic component. For $N=3$ and three distinct labels, every permuted copy is orthogonal to $|\Psi\rangle$, so
$t=c=0$ and $(p_{(3)},p_{(2,1)},p_{(1^3)})=(\tfrac16,\tfrac23,\tfrac16)=d_\lambda^2/N!$. A state with a repeated label has $p_{(1^3)}=0$, which is the Pauli principle expressed through the weights.

\subsection{Action of the permutation penalty on the sectors}
\label{app:penalty_action}
For a pair of registers $(i,j)$, the operator $\hat{\mathcal S}_{ij}$ acts nontrivially on symmetric states. The penalty therefore acts on the space of distinct pairs in the form of $\rho\sum_{i<j}(\hat{1}+\hat P_{ij})$. The sum of all transpositions is a class sum, hence central in the group algebra, so by Schur's lemma it is a scalar on each irrep, equal to $\kappa(\lambda)=\sum_{\text{boxes}}(\text{column}-\text{row})$ (the content sum of the Young diagram). The penalty eigenvalue on sector $\lambda$ is

\begin{equation}
  \varepsilon_\lambda=\rho\left[\frac{N(N-1)}{4}+\frac{\kappa(\lambda)}{2}\right].
  \label{eq:app_eps}
\end{equation}

where $\kappa(\lambda)=\sum_{\square\in\lambda}c(\square)$ is the content sum of the Young diagram~\cite{Jucys1974,Murphy1981,DiaconisShahshahani1981}. 

\begin{table}[htbp]
	\centering
	\caption{Irreducible representations $\lambda \vdash N$ of the symmetric group $S_N$ for $N=2,3$ and $4$ electrons, listing the representation dimension $d_\lambda$, and the normalized pairwise permutation penalty eigenvalue $\varepsilon_\lambda/\rho_{\mathrm{perm}}$ given by Eq.~\eqref{eq:app_eps}.}
	\label{tab:penalty_eigenvalues}
    \begin{tabular}{c|c|c|c|c|c}
        \hline\hline
        $N$ & $\lambda$ & $d_\lambda$ & $\kappa(\lambda)$ & $\dim\mathcal{H}^{[\lambda]}$ ($M=8$) & $\varepsilon_\lambda/\rho_{\mathrm{perm}}$\\ \hline
        2 & $(2)$ & 1 & $\phantom{-}1$ & 36 & $2$\\
        2 & $(1^2)$ & 1 & $-1$ & 28 & $0$\\ \hline
        3 & $(3)$ & 1 & $\phantom{-}3$ & 120 & $6$\\
        3 & $(2,1)$ & 2 & $\phantom{-}0$ & 336 & $3$\\
        3 & $(1^3)$ & 1 & $-3$ & 56 & $0$\\ \hline
        4 & $(4)$ & 1 & $\phantom{-}6$ & 330 & $12$\\
        4 & $(3,1)$ & 3 & $\phantom{-}2$ & 1890 & $8$\\
        4 & $(2,2)$ & 2 & $\phantom{-}0$ & 672 & $6$\\
        4 & $(2,1,1)$ & 3 & $-2$ & 1134 & $4$\\
        4 & $(1^4)$ & 1 & $-6$ & 70 & $0$\\
        \hline\hline
    \end{tabular}
\end{table}

For $\mathrm{H}_3$, the physical fermionic space has dimension $\binom{6}{3}=20$ rather than $56$, because two of the eight labels are illegal.

\section{Spin Constraints}

We finally return to the standard particle-number and spin constraints introduced earlier. Their roles differ in the present first-quantized representation from those in second quantization. In particular, no particle-number penalty is required, since the number of electrons $N$ is fixed by construction through the number of active electron registers. The term $\hat{H}_N$ is thus unnecessary here.

Additional spin constraints may nevertheless be useful. For a nonrelativistic spin-independent electronic Hamiltonian,
\begin{equation}
	\left[
	\hat{H},
	\hat{\mathbf{S}}^2
	\right]
	=
	\left[
	\hat{H},
	\hat{S}_z
	\right]
	=
	0,
\end{equation}
so that the total spin $S$ and its projection $M_S$ are good quantum numbers. Although unconstrained variational energy minimization should in principle select the energetically lowest spin multiplet, the previously introduced penalty operator $
\hat{H}_{S}$ may be used when a prescribed total spin $S$ is to be targeted, for example when a triplet state is sought even though a singlet lies lower in energy.


\begin{figure}
	\centering
	\includegraphics[width=0.48\textwidth]{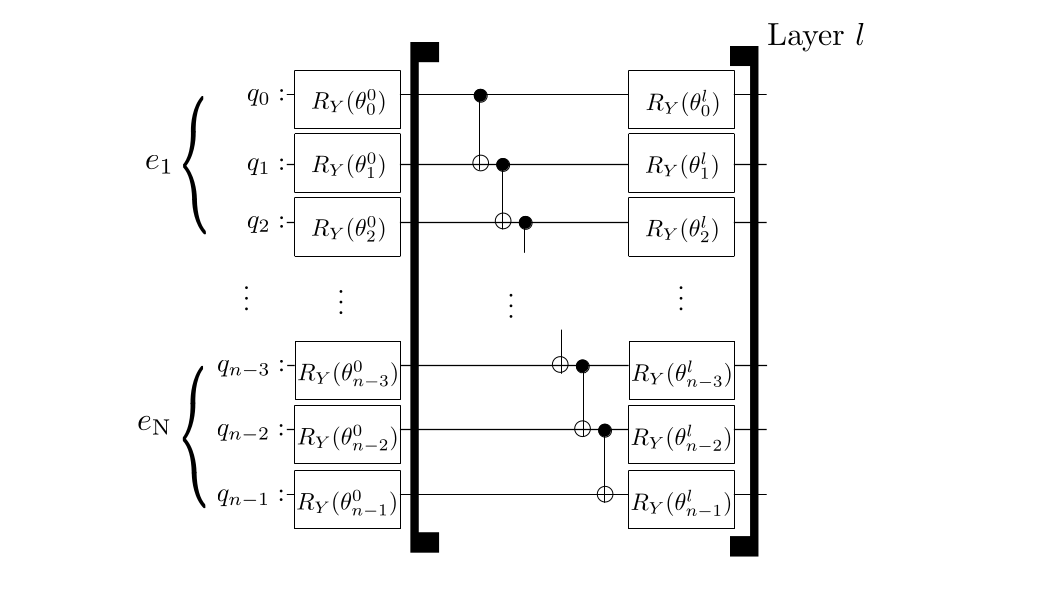}
	\caption{HEA circuit representation used in IVQE. The circuit inside the square brackets representing one layer $l$ is repeated $N_L$ times.}
	\label{fig:ivqe_cir}
\end{figure}

\begin{figure*}
	\centering
	\begin{minipage}{0.49\textwidth}
		\centering
		\includegraphics[width=\textwidth]{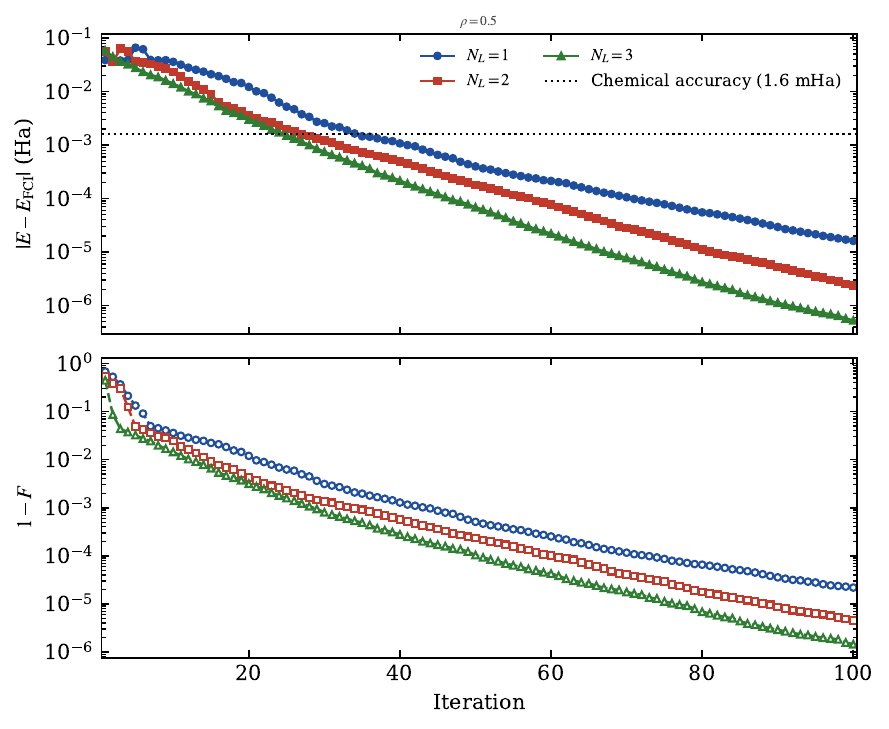}
	\end{minipage}
	\hfill
	\begin{minipage}{0.49\textwidth}
		\centering
		\includegraphics[width=\textwidth]{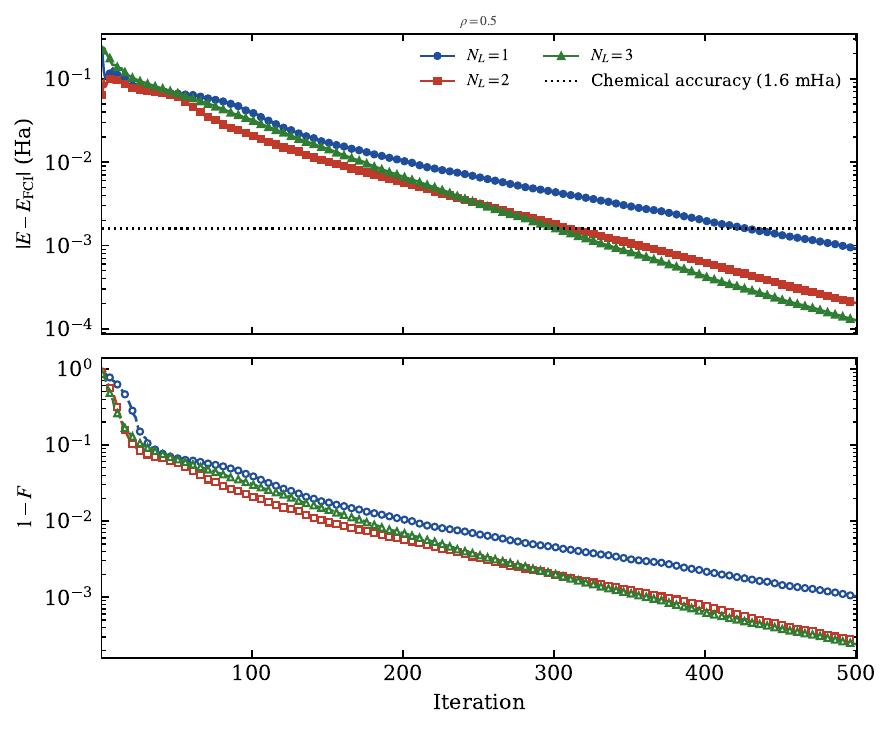}
	\end{minipage}
	\caption{Iterative VQE convergence for varying HEA circuit depths $N_L \in \{1, 2, 3\}$ for (left) the 9-qubit $\mathrm{H}_3$ system and (right) the 12-qubit $\mathrm{H}_4$ system. Top panels show the absolute energy error $\lvert E - E_{\mathrm{FCI}}\rvert$ relative to the chemical accuracy threshold ($1.59$~mHa, dotted horizontal line); bottom panels show the corresponding infidelity $1 - F$.}
	\label{fig:app_nl_convergence}
\end{figure*}

Alternatively, in a multistate variational treatment, a weak linear term proportional to $\hat{S}_z$ may be introduced,
\begin{equation}
\hat{H}_{\mathrm{pZeeman}}
=
\mu \hat{S}_z,
\end{equation}
where $\mu$ controls the strength of the perturbation. This term acts as a pseudo-Zeeman contribution that lifts the degeneracy between the different $M_S$ components of a given spin multiplet. For a sufficiently small value of $|\mu|$, it can therefore help resolve and separate these components during a multistate variational optimization while only weakly perturbing the underlying electronic spectrum. 

Unlike the quadratic penalty $\hat{H}_{M_S}$, the linear pseudo-Zeeman term does not target a prescribed value of $M_S$ through a vanishing penalty. Instead, it weakly separates the $M_S$ components according to their spin projection, with the sign of $\mu$ determining their energetic ordering. Because $\hat{H}_{\mathrm{pZeeman}}$ does not generally vanish for the selected component, the corresponding physical electronic energy should be evaluated from the expectation value of the original unperturbed Hamiltonian $\hat{H}$, with the pseudo-Zeeman contribution omitted.

\section{IVQE circuit implementation}
\label{app:ivqe_cir}
The HEA circuit used for IVQE in the simulation run is represented in Figure~\ref{fig:ivqe_cir}. The $e_N$ curly bracket represents the $N$ electron registers on the circuit. The layer $l$ can be repeated many times.

We provide IVQE results for $N_L = 1, 2, 3$ for the H$_3$ and H$_4$ molecular chains to check the convergence beyond a single HEA layer. All variational runs are initialized from the same Hartree-product state and follow the penalty strength $\rho$ up to $\rho_{\max} = 0.5$~Ha.

Figure~\ref{fig:app_nl_convergence} shows the improvement in convergence with increasing $N_L$ in the energy error $\lvert E_{\mathrm{phys}} - E_{\mathrm{FCI}}\rvert$ and the infidelity $1 - F$ across successive IVQE subspace iterations.

\end{document}